\documentclass[11pt,a4paper,twocolumn]{article}
\usepackage[T1]{fontenc}
\usepackage{lmodern}
\usepackage[top=2cm,bottom=2cm,left=1.8cm,right=1.8cm]{geometry}
\usepackage[expansion=false]{microtype}
\usepackage{amsmath,amssymb,mathtools}
\usepackage{graphicx,booktabs,tabularx,array,multirow}
\usepackage{algorithm,algpseudocode}
\usepackage{tikz,pgfplots}
\usepackage{cite}
\usepackage[font=small,labelfont=bf]{caption}
\usepackage[hyphens]{url}
\usepackage[hidelinks]{hyperref}
\newcommand{\papertitle}{Enhancing Learned Relevance Eviction with Temporal Optimization and Semantic Decision Models}
\newcommand{\paperkeywords}{Agentic Memory, Learned Relevance Eviction, Memory Forgetting, Temporal Optimization, Semantic Decision Models}
\title{\bfseries\papertitle}
\newcommand{\bahadirtatar}{Bahad{\i}r Tatar}
\newcommand{\cevatsener}{Cevat \c{S}ener}
\newcommand{\selahattincamici}{Selahattin \c{C}ami\c{c}i}
\newcommand{\muratozdemir}{Murat \"{O}zdemir}
\newcommand{\yasincakir}{Yasin \c{C}ak{\i}r}
\newcommand{\correspondingemail}{bahadirtatar@recruspace.com}
\author{\bahadirtatar\textsuperscript{1,*},\quad
  \cevatsener\textsuperscript{1,2},\quad
  \selahattincamici\textsuperscript{1},\quad
  \muratozdemir\textsuperscript{1},\quad
  \yasincakir\textsuperscript{1}\\[.5em]
  \small \textsuperscript{1}Recruspace LLC\quad
  \textsuperscript{2}Middle East Technical University\\[.15em]
  \small \textsuperscript{*}Corresponding Author:
  \href{mailto:\correspondingemail}{\correspondingemail}}
\date{}
\hypersetup{
  pdftitle={\papertitle},
  pdfauthor={\bahadirtatar, \cevatsener, \selahattincamici, \muratozdemir, \yasincakir},
  pdfkeywords={\paperkeywords}
}
\newcommand{\Select}{\operatorname{Select}}
\newcolumntype{Y}{>{\raggedright\arraybackslash}X}
\makeatletter
\renewcommand\section{\@startsection{section}{1}{\z@}{-3.5ex plus -1ex minus -.2ex}{2.3ex plus .2ex}{\normalfont\Large\bfseries\raggedright}}
\renewcommand\subsection{\@startsection{subsection}{2}{\z@}{-3.25ex plus -1ex minus -.2ex}{1.5ex plus .2ex}{\normalfont\large\bfseries\raggedright}}
\makeatother
\usetikzlibrary{arrows.meta,calc}
\pgfplotsset{compat=1.18}
\definecolor{FigInk}{HTML}{172330}
\definecolor{FigSlate}{HTML}{46596D}
\definecolor{FigTeal}{HTML}{00756A}
\definecolor{FigPurple}{HTML}{773D70}
\definecolor{FigGrid}{HTML}{DDE4EC}
\definecolor{FigSlatePale}{HTML}{F2F5F8}
\definecolor{FigTealPale}{HTML}{ECF6F3}
\definecolor{FigPurplePale}{HTML}{FAF0F7}
\definecolor{FigBlue}{HTML}{286491}
\definecolor{FigRose}{HTML}{A55383}
\definecolor{FigMint}{HTML}{4B8C80}
\definecolor{FigGold}{HTML}{987521}
\definecolor{FigGray}{HTML}{555B63}
\definecolor{FigOrange}{HTML}{A45527}
\definecolor{FigCharcoal}{HTML}{1A2229}
\newcommand{\figfont}[1]{\sffamily\fontsize{#1}{#1}\selectfont}
\newcommand{\figtitle}[1]{{\figfont{19}\bfseries #1}}
\newcommand{\figcount}[1]{{\figfont{23}\bfseries #1}}
\tikzset{
  paper diagram/.style={x=1pt,y=-1pt,every node/.style={font=\figfont{16},text=FigInk}},
  diagram box/.style={rounded corners=8pt,line width=1.5pt},
  diagram arrow/.style={-{Latex[length=8pt,width=8pt]},line width=2pt},
  diagram lines/.style={align=center,inner sep=0pt},
  diagram step/.style={circle,minimum size=24pt,inner sep=0pt,fill=FigTeal,text=white,font=\figfont{15}\bfseries},
}
\newcommand{\diagramBox}[4]{\draw[diagram box,draw=#1,fill=#1Pale] #2 rectangle #3;
  \node[diagram lines] at ($#2!.5!#3$) {#4};
}
\newcommand{\diagramStage}[5]{\draw[diagram box,draw=FigTeal,fill=FigTealPale] #2 rectangle #3;
  \node[diagram step] at #4 {#1};
  \node[diagram lines,yshift=-14pt] at ($#2!.5!#3$) {#5};
}
\pgfplotsset{
  paper axis/.style={
    scale only axis,axis lines=left,axis line style={draw=FigSlate,line width=1.4pt},
    tick style={draw=FigSlate,line width=1.2pt},tick align=outside,
    label style={font=\figfont{17},text=FigInk},
    tick label style={font=\figfont{16},text=FigSlate},
    major grid style={draw=FigGrid,line width=1.1pt},
    clip=false,
  },
  access axis/.style={
    paper axis,at={(0pt,0pt)},anchor=origin,
    ytick=\empty,axis y line=none,xmajorgrids,
    point meta=x,nodes near coords,nodes near coords align={horizontal},
    every node near coord/.append style={font=\figfont{17}\bfseries,text=FigInk,anchor=west},
  },
  capacity axis/.style={
    paper axis,width=352pt,height=212pt,xmin=8.8,xmax=41.2,ymin=0,
    xtick={10,20,30,40},xticklabel={\pgfmathprintnumber{\tick}\%},
    ymajorgrids,xlabel={WordPiece memory capacity},ylabel={Complete annotated sets},
    xlabel style={at={(axis description cs:.5,-.15)},anchor=north},
    ylabel style={at={(axis description cs:-.135,.5)},anchor=south},
    legend style={at={(1.04,1)},anchor=north west,draw=none,fill=none,
      cells={anchor=west},font=\figfont{15},inner sep=0pt,row sep=3pt},
    legend image post style={xscale=1.25},
    every axis plot/.append style={line width=2.5pt,mark size=4.3pt},
  },
  adapted plot/.style={FigSlate,dash pattern=on 6pt off 5pt,mark=o,mark options={solid,fill=white}},
  neutralized plot/.style={FigBlue,mark=square*,mark options={solid}},
  jev half plot/.style={FigRose,dash pattern=on 8pt off 5pt,mark=triangle*,mark options={solid}},
  jev three quarters plot/.style={FigPurple,mark=diamond*,mark options={solid}},
  temporal plot/.style={FigMint,only marks,mark=triangle*},
  neutral temporal plot/.style={FigTeal,only marks,mark=diamond*},
  shortest plot/.style={FigGold,mark=o,mark options={solid,fill=white}},
  centroid plot/.style={FigGray,dash pattern=on 2pt off 5pt,mark=square*,mark options={solid}},
  per token plot/.style={FigOrange,dash pattern=on 8pt off 4pt on 2pt off 4pt,mark=triangle*,mark options={solid}},
  length control plot/.style={FigCharcoal,only marks,mark=x},
}

\newcommand{\capacityLRESeries}{\addplot[adapted plot] coordinates {(10,15) (20,55) (30,105) (40,170)};
  \addlegendentry{Adapted Original LRE}
  \addplot[neutralized plot] coordinates {(10,20) (20,55) (30,126) (40,199)};
  \addlegendentry{Length-Neutralized LRE}
  \addplot[jev half plot] coordinates {(10,31) (20,69) (30,122) (40,210)};
  \addlegendentry{\shortstack[l]{Length-Neutralized LRE + Jev\\Broad, $\alpha=0.50$}}
  \addplot[jev three quarters plot] coordinates {(10,47) (20,85) (30,139) (40,230)};
  \addlegendentry{\shortstack[l]{Length-Neutralized LRE + Jev\\Broad, $\alpha=0.75$}}
  \addplot[temporal plot] coordinates {(20,72)};
  \addlegendentry{Temporal LRE}
  \addplot[neutral temporal plot] coordinates {(20,87)};
  \addlegendentry{Length + Temporal LRE}
}

\begin{document}
\twocolumn[\begin{@twocolumnfalse}
\vspace*{-1.85em}
\maketitle
\vspace{-3.15em}
\begin{abstract}
Long-horizon agents must decide which records to retain under a fixed storage budget before future queries are known. We extend Learned Relevance Eviction (LRE) by neutralizing its fitted log-length term, reallocating the token budget through temporal record exchanges, and using semantic decision scores from partial session views to adjust local rankings. At 20\% WordPiece capacity on SubtleMemory, Length + Temporal LRE preserves 87 complete evidence sets of 1,522 versus 55 for Adapted Original LRE (+58.18\% relative). Exploratory broad Jev fusion ($\alpha=0.75$) preserves 85 (+54.55\% against the same baseline). At the prespecified weight ($\alpha=0.50$), broad Jev increases complete sets returned by bounded hybrid retrieval from 32 to 57 of 1,522 (+78.13\%) and short-evidence preservation from 31 to 88 of 599 sessions (+183.87\%) relative to Length-Neutralized LRE. Shortest-First and Observable Length Control preserve more complete sets than either extension on SubtleMemory, and the matched Jev--Gemini comparison remains inconclusive. Rankings vary by dataset. On the previously exposed LoCoMo development histories, length neutralization alone raises history-macro complete retention from 34.05\% to 39.14\% (+5.09 percentage points). These results characterize annotated evidence retention and retrieval accessibility. Downstream answer accuracy remains unmeasured.
\end{abstract}
\par\vspace{.75em}
\end{@twocolumnfalse}
]
\section{Introduction}
Long-horizon agents rely on records of earlier commitments, corrections, preferences, and intermediate results. The relevance of a record can change as a conversation develops, but a finite memory budget eventually requires choosing which records to preserve. Existing systems manage this constraint through storage tiers, retrieval, compression, and forgetting \cite{packer2023memgpt,zhong2024memorybank,chhikara2025mem0}. Retrieval ranks available records after a query is known. Eviction chooses which records will remain available before future queries are known. A later query cannot retrieve an evicted record from the retained state, and losing a single target can make an otherwise well-preserved evidence set incomplete.

Learned Relevance Eviction (LRE) \cite{lia2026lre} estimates record relevance from supervision. Under our token-budget adaptation, each record also consumes a number of WordPieces that varies with its length. The fitted log-length contribution can influence priority while the separate token cap determines feasibility. Temporal utility provides a second signal through cues such as dates and corrections and through the representation of timestamps in the retained state. A direct decision-model assessment supplies a third signal by rating the apparent durability and distinctiveness of visible record content without the future query.

We study three questions. \textbf{RQ1} asks whether length neutralization and temporal budget reallocation improve evidence preservation in adapted LRE. \textbf{RQ2} asks whether direct semantic decision-model assessments improve length-neutralized LRE under a constrained memory capacity. \textbf{RQ3} asks how semantic integration affects short-evidence preservation, retrieval accessibility, and retention across memory capacities.

This paper presents the current findings of an ongoing research effort on adaptive memory eviction for long-horizon agents. Further experiments are planned as part of this continuing research.

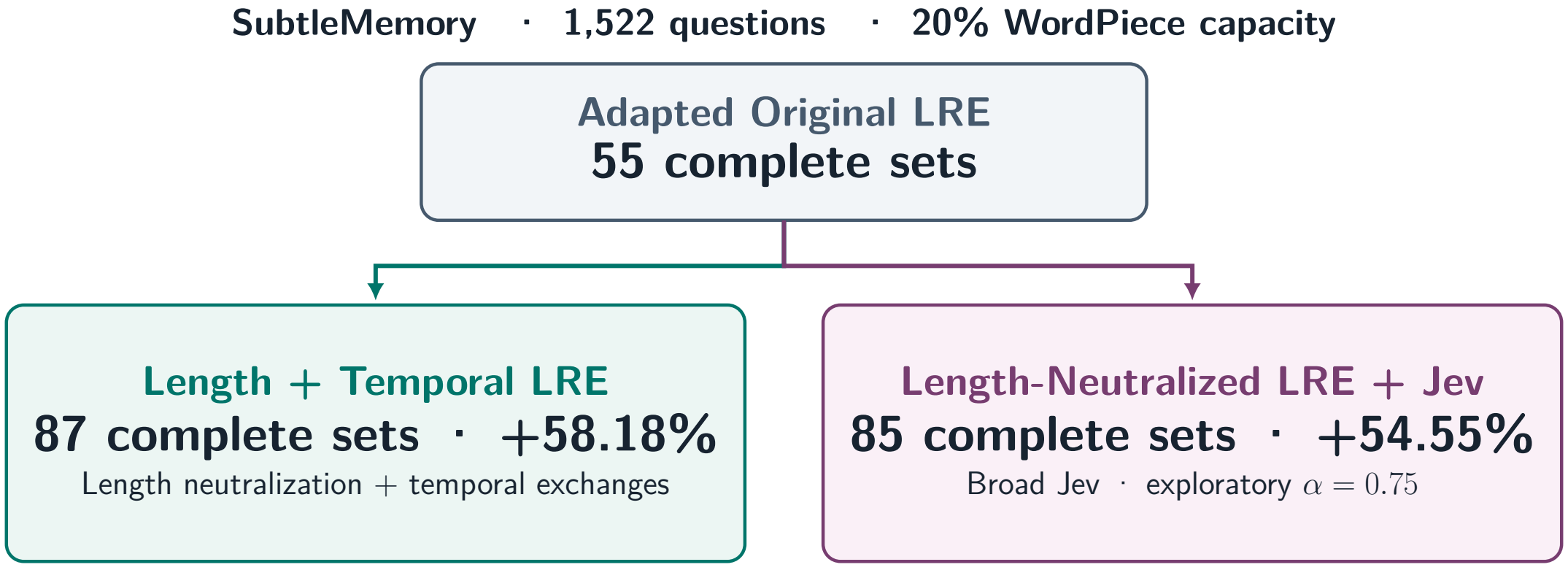
\begin{figure*}[tp]
\centering
\resizebox{.86\textwidth}{!}{\begin{tikzpicture}[paper diagram]
  \path[use as bounding box] (0,0) rectangle (760,285);
  \node[font=\figfont{17}\bfseries] at (380,24)
    {SubtleMemory \enspace\textperiodcentered\enspace 1,522 questions
     \enspace\textperiodcentered\enspace 20\% WordPiece capacity};
  \diagramBox{FigSlate}{(213,42)}{(547,114)}{\textcolor{FigSlate}{\figtitle{Adapted Original LRE}}\\[3pt]
    \figcount{55 complete sets}}
  \draw[diagram arrow,FigTeal] (380,114) -- (380,135) -- (192,135) -- (192,151);
  \draw[diagram arrow,FigPurple] (380,114) -- (380,135) -- (568,135) -- (568,151);
  \diagramBox{FigTeal}{(22,153)}{(362,271)}{\textcolor{FigTeal}{\figtitle{Length + Temporal LRE}}\\[4pt]
    \figcount{87 complete sets \textperiodcentered\ +58.18\%}\\[4pt]
    {\figfont{15}Length neutralization + temporal exchanges}}
  \diagramBox{FigPurple}{(398,153)}{(738,271)}{\textcolor{FigPurple}{\figtitle{Length-Neutralized LRE + Jev}}\\[4pt]
    \figcount{85 complete sets \textperiodcentered\ +54.55\%}\\[4pt]
    {\figfont{15}Broad Jev \textperiodcentered\ exploratory $\alpha=0.75$}}
\end{tikzpicture}}
\caption{Focused comparison of Adapted Original LRE and the two proposed extensions. The counts are complete annotated evidence sets on SubtleMemory at 20\% WordPiece memory capacity. Percentages are relative to Adapted Original LRE. Table~\ref{tab:controls} reports the broader control comparison.}
\label{fig:overview}
\end{figure*}

\begin{table*}[tp]
\centering
\small
\caption{Principal scientific findings at 20\% WordPiece memory capacity.}
\label{tab:headlines}
\begin{tabularx}{\textwidth}{@{}YlY@{}}
\toprule
Finding & Result & Comparison \\
\midrule
\textbf{Length + Temporal LRE} & +58.18\% & SubtleMemory, 55 to 87 of 1,522 complete sets \\
\textbf{Length-Neutralized LRE + Jev} & +54.55\% & SubtleMemory, 55 to 85 of 1,522 complete sets, exploratory broad $\alpha=0.75$ \\
LoCoMo history-macro performance & +5.09 pp & LoCoMo development, 34.05\% to 39.14\% history macro \\
Jev-enhanced hybrid retrieval & +78.13\% & SubtleMemory, 32 to 57 of 1,522 complete sets, prespecified broad $\alpha=0.50$ \\
Jev-enhanced short-evidence preservation & +183.87\% & SubtleMemory, 31 to 88 of 599 short gold sessions, prespecified broad $\alpha=0.50$ \\
\bottomrule
\end{tabularx}
\par\smallskip\parbox{\textwidth}{\footnotesize Complete-retention and LoCoMo comparisons use Adapted Original LRE as the reference. Retrieval and short-evidence comparisons use Length-Neutralized LRE. Percentage changes are relative, and pp denotes percentage points.}
\end{table*}

\paragraph{Length + Temporal LRE.}
We remove the explicit log-length contribution with the fitted coefficients held fixed, then search a bounded set of whole-record exchanges under the original token cap. On SubtleMemory at 20\% capacity, the method preserves 87 of 1,522 complete annotated evidence sets versus 55 for Adapted Original LRE (+58.18\% relative).

\newpage
\paragraph{Length-Neutralized LRE + Jev.}
We augment the length-neutralized score with direct Jev assessments on eligible session views. The strongest observed broad setting, exploratory at $\alpha=0.75$, preserves 85 of 1,522 complete sets versus 55 for Adapted Original LRE (+54.55\% relative). Figure~\ref{fig:overview} displays the two extensions and Table~\ref{tab:headlines} summarizes the focal results. The wider control comparisons place these baseline-relative gains in context.
\section{Related Work}
\subsection{Long-Term Agentic Memory}
Generative Agents stores episodic observations and combines recency, importance, and relevance for access \cite{park2023generative}. Its reflection mechanism also converts experiences into higher-level entries. MemGPT uses a tiered architecture in which explicit operations move information between a limited context and external storage \cite{packer2023memgpt}. Mem0 extracts and updates persistent user information \cite{chhikara2025mem0}. These systems locate memory decisions at different points in the agent pipeline. Our retained state consists of existing conversational records, so each policy can be evaluated against the same record-level annotations and token costs.

\subsection{Memory Forgetting and Eviction}
MemoryBank updates memory strength with a forgetting-curve-inspired rule and reinforces entries when revisited \cite{zhong2024memorybank}. LRE learns what to preserve from record relevance labels or future reuse signals \cite{lia2026lre}. Compression offers a complementary intervention. LLMLingua reduces prompt length through token-level compression \cite{jiang2023llmlingua}, while ACON optimizes context compression for long-horizon tasks \cite{kang2025acon}. These mechanisms change the representation available downstream. Retaining and dropping complete original records gives an unambiguous mapping from each selected state to the benchmark annotations.

\subsection{Learned Relevance and Budget-Constrained Selection}
LRE connects supervised relevance scores to an additive retention objective \cite{lia2026lre}. A rank suffices when each record consumes one slot. Under heterogeneous costs, an additive objective with an integral capacity is a knapsack problem and ranking by either value or value density is a heuristic. The experimental endpoint introduces a second distinction. An additive scoring rule values records separately, but complete-set evaluation gives credit only when all annotated supports survive. We study changes to the prioritization and selection policy while keeping the scorer's original fitted parameters available for comparison.

\subsection{Temporal Memory Optimization}
Recency helps when new information supersedes old information, and reactivation can preserve relevant older facts \cite{park2023generative,zhong2024memorybank}. Relative expressions, dated events, and corrections can also make an older record valuable even when age is a poor indicator of utility. The temporal intervention studied here credits marker diversity and discounts timestamps already represented in the initial state. Its bounded exchange stage uses those cues to compare feasible combinations of records. The utility captures observable signals associated with time, with no explicit reconstruction of event chronology or correction chains.

\subsection{Semantic Decision Models}
Assessing the long-term value of a memory record differs from estimating its relevance to an observed query. Here Jev \cite{typesafejev} and Gemini \cite{googlegemini} assess predefined dimensions of memory value from a record view. Their outputs are scalar ranking signals. The benchmark design distinguishes an operational comparison on broadly assessed records from an equal-coverage comparison in which both providers see the same subset.

\subsection{Conversational Memory Benchmarks}
LoCoMo provides long, multi-session conversations with evidence-linked questions covering multiple reasoning categories \cite{maharana2024locomo}. LongMemEval focuses on persistent assistant memory abilities across histories with relevant and filler sessions \cite{wu2025longmemeval}. SubtleMemory targets fine distinctions among related memories and supplies target sessions at case level \cite{wang2026subtlememory}. RUMBA provides a separate conversational-memory benchmark \cite{shevtsova2026rumba}. Different sources, record granularities, and annotation rules make direct cross-benchmark comparisons of retention rates difficult even when the same nominal token fraction is used.
\section{Background and Original Learned Relevance Eviction}
\subsection{Published objective and protocols}
Published LRE uses a lightweight binary relevance scorer trained on prior trajectories \cite{lia2026lre}. Its additive objective values each retained item by its learned sigmoid score. For heterogeneous item costs, the generic greedy selector orders items by relevance per unit cost, skips unaffordable items, and reconstructs chronological order. With equal costs, taking the highest scores maximizes the additive objective. Agent evaluation separately protects recent context and learns from future reuse of introduced identifiers or numbers. The released agent path uses ten prefix features, supports logistic and boosted-tree scoring, and can pair adjacent older messages before selection. Published conversational experiments use turns or sessions and unit-count capacity without a protected recent tail. Supervised conversational labels come from annotated evidence, and a separate proxy variant thresholds overlap with answer tokens.

\subsection{Reproduced supervised scorer}
Let $M=(r_0,\ldots,r_{n-1})$ be one ordered history. A record $r$ has a text representation, a position, and an associated timestamp when defined. Let $x_r$ denote its term frequency--inverse document frequency (TF--IDF) vector and $u_r$ its training-standardized structural vector. The fitted score is
\begin{equation}
 \begin{aligned}
 z_1(r)&=b+w^\top x_r+\beta^\top u_r,\\
 p_1(r)&=\sigma(z_1(r)),\quad \sigma(z)=\frac{1}{1+e^{-z}},
 \end{aligned}
 \label{eq:original}
\end{equation}
where $b$ is the intercept and $w$ and $\beta$ are frozen coefficients. The supervised implementation uses English-stopword TF--IDF unigrams with a vocabulary cap of 10,000 and class-balanced logistic regression with $\ell_2$ regularization. Its six features are zero-based index divided by history size, reciprocal remaining positions, $\log(1+\text{whitespace word count})$, digit count, question-mark presence, and count of initially capitalized words. The batch conversational path has access to final history size when computing these features.

We reproduce the supervised conversational scorer of Lia and Mazumder, retaining its feature representation and scoring architecture. The upstream conversational protocol uses leave-one-conversation-out fits on LoCoMo and grouped five-fold fits for its LongMemEval question-answering experiments. It excludes training rows whose raw text exactly duplicates a test-fold record. We use conversation-held-out fits for LoCoMo. For SubtleMemory, we transfer an existing LongMemEval session-level fit and freeze its vectorizer, scaler, and coefficients before scoring SubtleMemory. No SubtleMemory support annotations enter this fit.

\subsection{WordPiece adaptation}
For a whole record, cost is
\begin{equation}
 \begin{aligned}
 c(r)&=1+|\operatorname{WordPiece}(r)|,\\
 B_b&=\left\lfloor\frac{b}{100}\sum_{r\in M}c(r)\right\rfloor .
 \end{aligned}
 \label{eq:budget}
\end{equation}
Here the subscript $b$ denotes a capacity percentage. Costs count untruncated WordPieces without tokenizer-added special tokens and add one separator per record. The retained state $T$ is a subsequence of $M$ satisfying $\sum_{r\in T} c(r)\le B_b$. Our selector takes stable descending score order with ties resolved by lower original index. It scans the complete list, admits each record that fits, and returns the selected records in original order. Adapted Original LRE uses $p_1$ as its priority. The score-density alternative is reported separately. There is no protected tail in the adapted conversational experiment.

The adapted whole-record token cap and the original conversational unit cap can retain very different subsets at the same nominal percentage. The reported baseline therefore identifies the reproduced supervised scoring component and the study-specific selector together. Given a feature matrix, the sparse score computation scales with its nonzero entries, and the adapted selection stage takes $O(n\log n)$ time including sorting.
\section{Proposed Methods}
\subsection{Length-Neutralized Relevance Scoring}
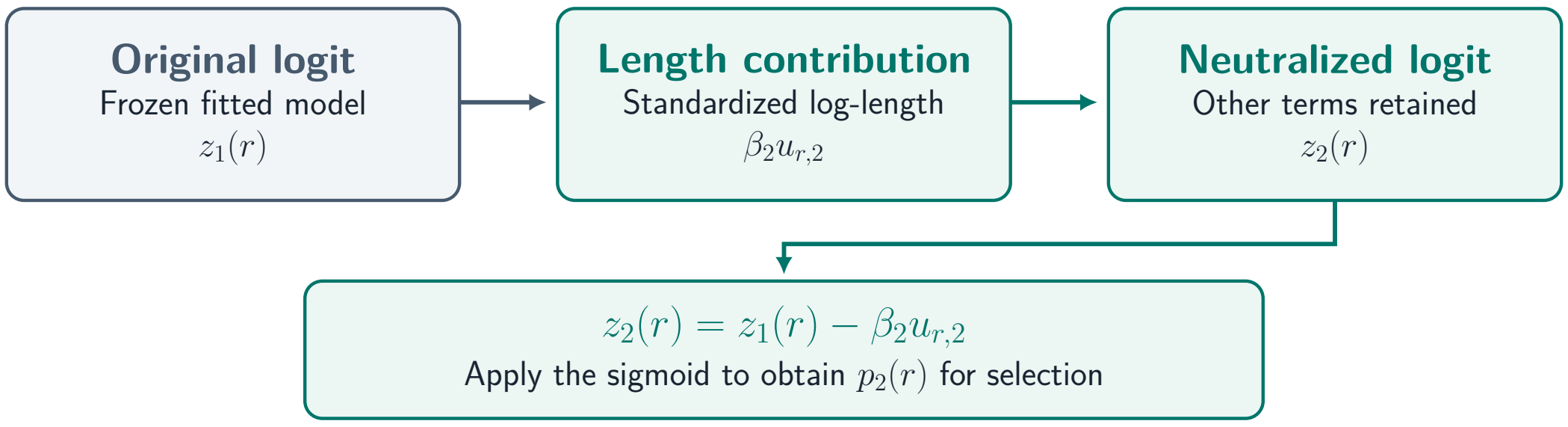
\begin{figure*}[tp]
\centering
\resizebox{.82\textwidth}{!}{\begin{tikzpicture}[paper diagram]
  \path[use as bounding box] (0,0) rectangle (740,213);
  \diagramBox{FigSlate}{(13,12)}{(221,100)}{\textcolor{FigSlate}{\figtitle{Original logit}}\\[3pt]
    Frozen fitted model\\[3pt] $z_1(r)$}
  \diagramBox{FigTeal}{(266,12)}{(474,100)}{\textcolor{FigTeal}{\figtitle{Length contribution}}\\[3pt]
    Standardized log-length\\[3pt] $\beta_2u_{r,2}$}
  \diagramBox{FigTeal}{(519,12)}{(727,100)}{\textcolor{FigTeal}{\figtitle{Neutralized logit}}\\[3pt]
    Other terms retained\\[3pt] $z_2(r)$}
  \draw[diagram arrow,FigSlate] (221,55) -- (261,55);
  \draw[diagram arrow,FigTeal] (474,55) -- (514,55);
  \draw[diagram arrow,FigTeal] (623,100) -- (623,120) -- (370,120) -- (370,134);
  \diagramBox{FigTeal}{(150,137)}{(590,200)}{\textcolor{FigTeal}{\figtitle{$z_2(r)=z_1(r)-\beta_2u_{r,2}$}}\\[4pt]
    Apply the sigmoid to obtain $p_2(r)$ for selection}
\end{tikzpicture}}
\caption{Fixed-coefficient length neutralization. The fitted logit loses only the explicit standardized log-length contribution. The sigmoid maps the resulting logit to the score used for selection.}
\label{fig:neutral}
\end{figure*}

The fitted log-length coefficient directly changes ordering, while the budget charges for token length at selection time. To isolate the explicit term, we hold all fitted parameters fixed and set the standardized log-length coordinate to zero during scoring:
\begin{equation}
 \begin{aligned}
 z_2(r)&=z_1(r)-\beta_2u_{r,2},\\
 p_i(r)&=\sigma(z_i(r)),\quad i\in\{1,2\}.
 \end{aligned}
 \label{eq:neutral}
\end{equation}
Coordinates are zero-indexed. Zero in this standardized coordinate is the training mean on the log-length scale. The intervention is an inference-time contribution ablation. Lexical features, the remaining structural coordinates, and the cost constraint can still favor or encode particular lengths. Length-Neutralized LRE uses $\Select(p_2,B_b)$, with $\Select$ denoting the capacity-constrained stable scan defined above. Figure~\ref{fig:neutral} shows where the ablation enters the scoring path.

\begin{figure*}[tp]
\centering
\resizebox{.82\textwidth}{!}{\begin{tikzpicture}[paper diagram]
  \path[use as bounding box] (0,0) rectangle (760,287);
  \diagramStage{1}{(12,10)}{(231,124)}{(121.5,32)}{\textcolor{FigTeal}{\bfseries Length-Neutralized}\\
    \textcolor{FigTeal}{\bfseries Relevance Scoring}\\[3pt]
    Subtract the length term}
  \diagramStage{2}{(271,10)}{(490,124)}{(380.5,32)}{\textcolor{FigTeal}{\bfseries Initial Memory State}\\[3pt]
    Select whole records under\\ the 20\% WordPiece cap}
  \diagramStage{3}{(530,10)}{(749,124)}{(639.5,32)}{\textcolor{FigTeal}{\bfseries Temporal Candidate}\\
    \textcolor{FigTeal}{\bfseries Exchange Generation}\\[3pt]
    Shortlist exchange groups}
  \draw[diagram arrow,FigTeal] (231,67) -- (267,67);
  \draw[diagram arrow,FigTeal] (490,67) -- (526,67);
  \draw[diagram arrow,FigTeal] (640,124) -- (640,140) -- (574,140) -- (574,165);
  \diagramStage{4}{(400,169)}{(747,277)}{(573.5,191)}{\textcolor{FigTeal}{\figtitle{Compatible Exchange Search}}\\[3pt]
    Check slack and compatibility\\
    Maximize temporal utility over $\leq 3$ actions}
  \draw[diagram arrow,FigTeal] (400,223) -- (363,223);
  \diagramStage{5}{(14,169)}{(359,277)}{(186.5,191)}{\textcolor{FigTeal}{\figtitle{Final Retained Memory State}}\\[3pt]
    Apply the chosen exchanges together\\
    Return whole records in original order}
\end{tikzpicture}}
\caption{Length + Temporal LRE. Neutralized scoring initializes the capped state. Candidate generation proposes whole-record exchanges. Optimization checks compatibility and slack over the bounded search before applying the chosen exchanges and restoring chronology.}
\label{fig:temporal}
\end{figure*}
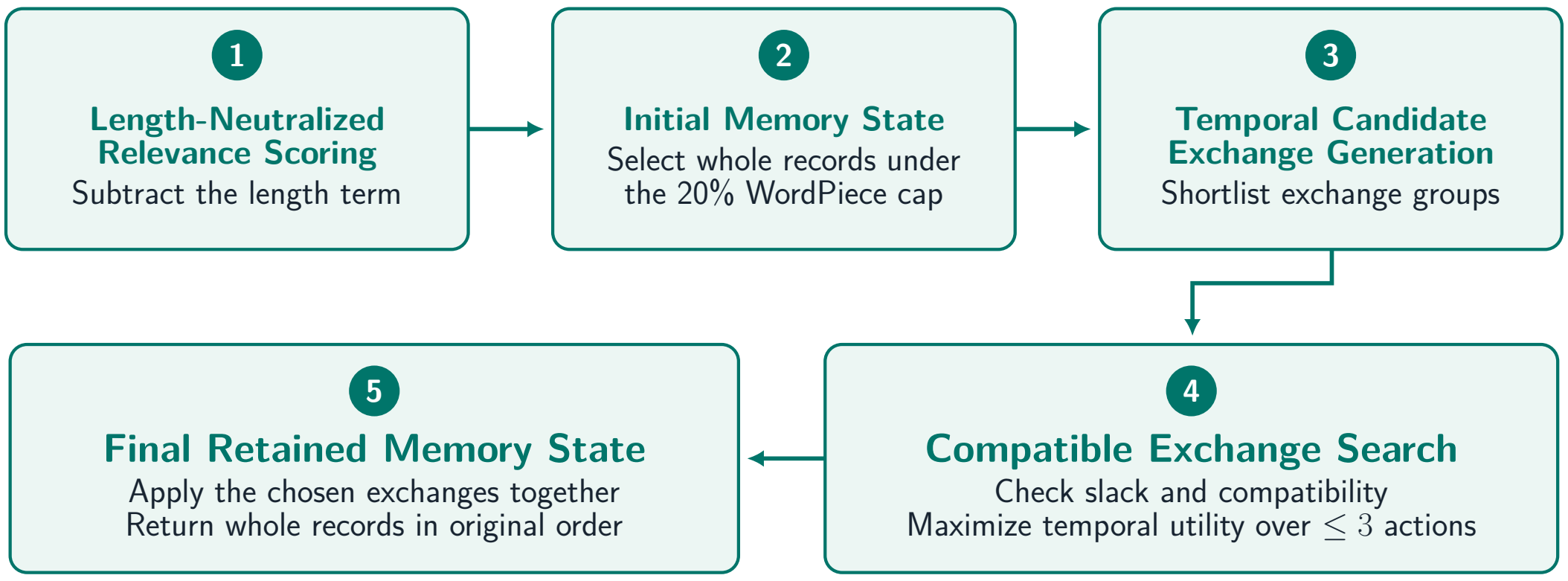

\subsection{Temporal Budget Reallocation}
Given an initial state $T_0$, define slack $S=B_b-\sum_{r\in T_0}c(r)$. For record $r_i$ at timestamp $t_i$, compute
\begin{equation}
 \tau_i =
 \frac{\min(6,\#\text{unique time markers in }r_i)/6}
 {1+\log\!\left(1+\#\{j\in T_0:t_j=t_i\}\right)} .
 \label{eq:temporal}
\end{equation}
Timestamp equality uses the original strings. Marker matches include month names, years, change or correction expressions, and relative-time vocabulary. The saturation cap limits the contribution of repeated cue types, and the denominator discounts timestamps represented in $T_0$. All utilities and candidate groups are constructed against that initial state.

A proposed action $a=(D_a,A_a)$ removes $D_a\subseteq T_0$ and adds $A_a\subseteq M\setminus T_0$. It changes token occupancy by
\begin{equation}
 \delta(a)=\sum_{i\in A_a}c(r_i)-\sum_{i\in D_a}c(r_i).
\end{equation}
Seven ranking channels propose recipients and donors using relevance, relevance relative to cost, lexical and factual cues, novelty, temporal utility, neutralized relevance, and a weighted mixture. Candidate generation retains a bounded and interleaved list of one-for-one and other actions. Appendix~\ref{app:algorithms} gives the shortlist limits, ordering, and scoring used by the implementation.

From this list, consider the empty set and combinations of one to three actions. Feasible combinations use each record at most once per direction, respect required-record dependencies, and have total $\delta$ at most $S$. The executed actions have empty dependency sets. The objective sums the per-action temporal utility gains, rounded to ten decimal places before summation:
\begin{equation}
 \max_{\mathcal A\ {\rm feasible}}\;\sum_{a\in\mathcal A}
 \operatorname{round}_{10}\!\left(\sum_{i\in A_a}\tau_i-\sum_{i\in D_a}\tau_i\right).
 \label{eq:actions}
\end{equation}
Ties favor fewer actions and then the first lexicographically enumerated index tuple. The winning actions are applied simultaneously. Figure~\ref{fig:temporal} shows how the initial cap, shortlists, and compatibility checks interact. The objective is optimized over the generated finite action list. Its construction imposes no global optimality over retained states.

\subsection{Length + Temporal LRE}
Length + Temporal LRE starts from the state $\Select(p_2,B_{20})$ and supplies $p_2$ to both relevance channels of the exchange generator. Using the same neutralized signal in both channels prevents reintroducing the explicit fitted length contribution into the shortlist through the original-score channel. Temporal LRE starts from $\Select(p_1,B_{20})$ and supplies $p_1$ and $p_2$ to the original and neutral score channels, respectively. Both use the same temporal objective at 20\% WordPiece capacity. The comparison changes the initial state and replaces the original-score input to candidate generation, which feeds the relevance, efficiency, and mixed channels. Their individual contributions remain unisolated.

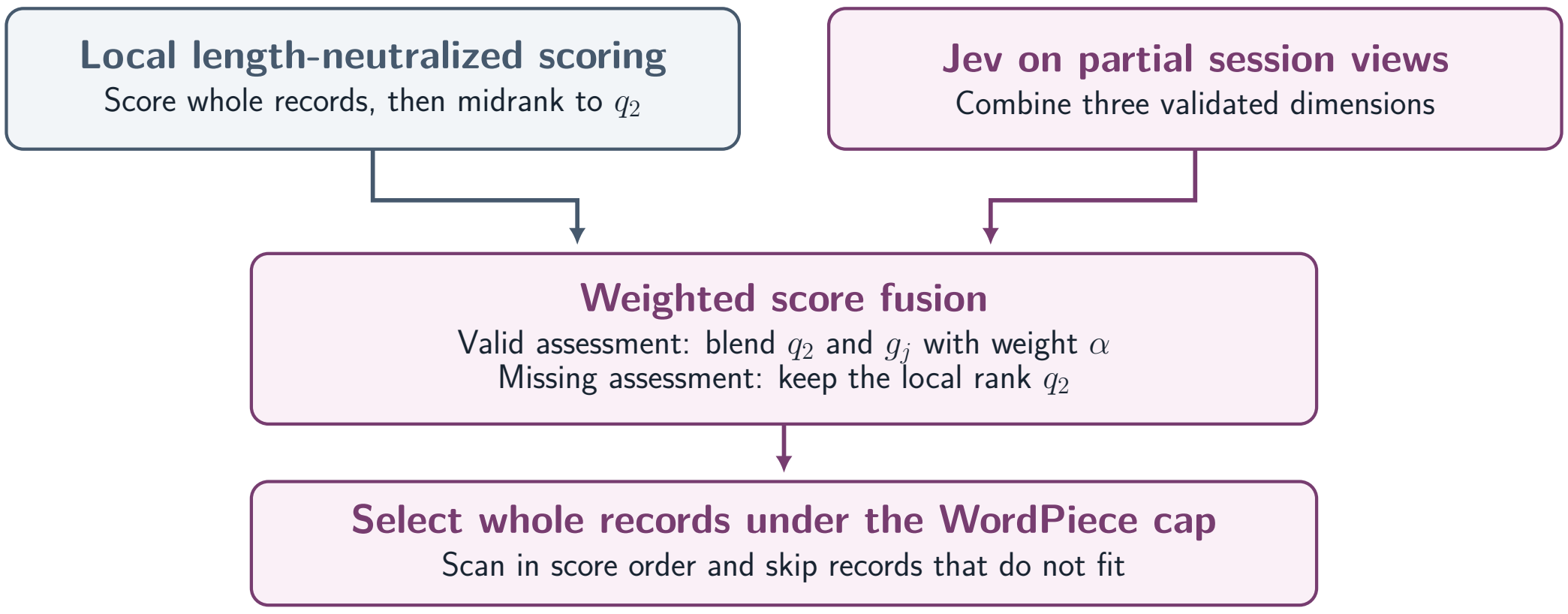
\begin{figure*}[tp]
\centering
\resizebox{.82\textwidth}{!}{\begin{tikzpicture}[paper diagram]
  \path[use as bounding box] (0,0) rectangle (760,307);
  \diagramBox{FigSlate}{(15,13)}{(359,79)}{\textcolor{FigSlate}{\figtitle{Local length-neutralized scoring}}\\[4pt]
    Score whole records, then midrank to $q_2$}
  \diagramBox{FigPurple}{(401,13)}{(745,79)}{\textcolor{FigPurple}{\figtitle{Jev on partial session views}}\\[4pt]
    Combine three validated dimensions}
  \draw[diagram arrow,FigSlate] (187,79) -- (187,103) -- (283,103) -- (283,124);
  \draw[diagram arrow,FigPurple] (573,79) -- (573,103) -- (477,103) -- (477,124);
  \diagramBox{FigPurple}{(130,128)}{(630,208)}{\textcolor{FigPurple}{\figtitle{Weighted score fusion}}\\[4pt]
    Valid assessment: blend $q_2$ and $g_j$ with weight $\alpha$\\
    Missing assessment: keep the local rank $q_2$}
  \draw[diagram arrow,FigPurple] (380,208) -- (380,231);
  \diagramBox{FigPurple}{(130,235)}{(630,293)}{\textcolor{FigPurple}{\figtitle{Select whole records under the WordPiece cap}}\\[4pt]
    Scan in score order and skip records that do not fit}
\end{tikzpicture}}
\caption{Jev-assisted selection. Valid typed scores from partial views adjust within-history local priorities. Every selected record is charged its own full-session WordPiece cost. Broad $\alpha=0.50$ was prespecified and broad $\alpha=0.75$ was the strongest observed exploratory setting at the primary capacity.}
\label{fig:jev}
\end{figure*}

\subsection{Jev-Assisted Semantic Relevance}
The second intervention uses direct assessments of three dimensions for a record $r$: durable specificity $d(r)$, temporal or numerical value $t(r)$, and distinctiveness or loss risk $l(r)$. The assessed scores lie in $[0,1]$. For Jev,
\begin{equation}
 g_J(r)=0.55d(r)+0.15t(r)+0.30l(r).
 \label{eq:jev}
\end{equation}
Let $q_i(r)$ denote the normalized within-history midrank of $p_i(r)$, with ranks starting at one. Let $\alpha$ be the weight on the semantic score and $C$ the set of records with valid assessments:
\begin{equation}
 \begin{aligned}
 q_i(r)&=\frac{\operatorname{midrank}_{M}(p_i(r))-0.5}{n},\\
 s_i(r)&=
 \begin{cases}
 (1-\alpha)q_i(r)+\alpha g_J(r), & r\in C,\\
 q_i(r), & r\notin C.
 \end{cases}
 \end{aligned}
 \label{eq:blend}
\end{equation}
Midranks leave tied local scores tied and preserve local order before provider adjustment. For assessed records in the exploratory $\alpha=0.75$ setting, $s_2(r)=0.25q_2(r)+0.75g_J(r)$. The local term and the provider signal have different scales and no shared probability calibration. In Length-Neutralized LRE + Jev ($i=2$), valid assessed records receive a weighted blend and unassessed records retain their local priority. Figure~\ref{fig:jev} distinguishes the partial model view from the complete local selection unit. The final retained set is $\Select(s_2,B_b)$. There is no hard veto or model training on the returned scores.

\subsection{Gemini and Combined Semantic Comparisons}
Gemini 3.1 Flash-Lite scores the same three dimensions using schema-constrained integers from 0 to 4. Division by four puts the validated dimensions on the same numerical range as Jev's typed outputs. Equation~\eqref{eq:jev} supplies the same weights to obtain $g_G$. On the intersection of valid views, the matched arms independently substitute $g_J$, $g_G$, or $(g_J+g_G)/2$ into Equation~\eqref{eq:blend}. The primary matched comparisons use Length-Neutralized LRE and prespecified $\alpha=0.50$. All semantic conditions adjust ranking scores and use whole-record selection without temporal exchanges.
\section{Experimental Methodology}
\subsection{Datasets}
\paragraph{SubtleMemory.} The SubtleMemory benchmark \cite{wang2026subtlememory} contains 2,364 sessions across ten persona histories. Its 1,090 cases contribute 1,522 questions. We preserve the published order and represent each session as a role-prefixed record. All questions in a case inherit the same annotated target-session set. Full-corpus local evaluation includes every history and all questions, including records ineligible for provider assessment. Target sets describe annotated memory variants and can exceed the evidence needed for a correct answer.

\paragraph{LoCoMo.} We use ten previously exposed conversations with 5,882 turns \cite{maharana2024locomo}. Of 1,986 published questions, 1,540 satisfy the loader's question and answer eligibility rules and exclusion of category 5. Normalization and turn-ID mapping leave 1,527 questions with at least one usable evidence reference. The 13 excluded questions have unusable or empty support mappings. Invalid references within otherwise usable questions are dropped. Records are individual original turns. All LoCoMo comparisons in the paper use local scoring and retrieval. No LoCoMo benchmark record was sent to Jev or Gemini in the LRE experiments.

\paragraph{LongMemEval-S.} The original LongMemEval-S benchmark \cite{wu2025longmemeval} contributes a 101-history development diagnostic from an existing provenance-group-held-out split. We use its original session units and supplied supports.

\subsection{Memory Representation and Capacity}
Capacity is computed per history using Equation~\eqref{eq:budget}. We use the uncased WordPiece tokenizer of the all-MiniLM-L6-v2 checkpoint \cite{minilmcheckpoint}. The primary budget is 20\% of the full-history WordPiece cost, with 10\%, 30\%, and 40\% measured for applicable methods. The separate 650-byte external limit applies only to projected message text. The selector stores original complete turns or sessions and restores chronology. Each policy commits a state once per full history and before the observer opens any evaluation questions or target mappings. This is query-blind batch retention. Token occupancy, summed length-prefixed UTF-8 storage, and summed record-level Zstandard level~6 compressed bytes describe separate resource measures.

\subsection{Baselines and Experimental Conditions}
The local baselines are Adapted Original LRE and Length-Neutralized LRE. The two temporal record-exchange policies were evaluated only at 20\% capacity. Local controls are TF--IDF Centroid, which orders normalized vectors by their dot product with the within-history centroid, Shortest-First, which directly orders records by whitespace word count, Relevance per Token, which divides the Adapted Original LRE score by WordPiece cost, and Boosted-Tree Relevance Scoring on LoCoMo. Full Memory is the unrestricted reference ceiling.

Broad Jev adjusts local scores on all 1,170 sessions with valid Jev assessments. We test both local anchors. Matched fusion adjusts Length-Neutralized LRE on the common 427 sessions with valid scores from both providers. The prespecified weight is $\alpha=0.50$, with exploratory sensitivities at $\alpha=0.25$ and $0.75$. The exploratory matched temporal reweighting uses dimension weights $(0.40,0.35,0.25)$ within the semantic score and leaves the record selector unchanged.

Within each assessed population, Observable-Feature Control ranks unique factual-pattern matches per WordPiece, and Deterministic Random-Score Control ranks one fixed pseudorandom assignment based on history and record position. Observable Length Control ranks negative WordPiece costs. Each uses within-coverage midranks as a supplemental signal in Equation~\eqref{eq:blend}, blending with learned local ranks and leaving unadjusted records at their local rank. The three broad score controls were added after inspection of the primary outcomes and are exploratory diagnostics at 20\% and $\alpha=0.50$.

\subsection{Semantic Model Assessment}
Of 2,364 SubtleMemory sessions, external eligibility screening excluded 1,187 external-seed sessions, four sessions that matched screening patterns, and three whose first complete message could not fit the byte cap. Eligible views contain the longest leading sequence of complete role-prefixed messages that fits within 650 UTF-8 bytes, counting separators between messages. Visible and original message counts, a timestamp, and an opaque position accompany the capped text. The median visible fraction among the 1,170 eligible sessions was 6.56\% of original serialized session bytes. Questions, answers, evidence annotations, original session identifiers, and persona profiles were withheld. Full original sessions remain available to local scoring and selection, with each retained session charged its full WordPiece cost.

Sessions were ordered deterministically within each history and dispatched round-robin across histories, in batches of up to 12. Jev 1.14.0 assessed every eligible session. Gemini 3.1 Flash-Lite also received every third batch within each history. Providers scored the visible content and were instructed to express uncertainty about incomplete views. Jev returned typed continuous dimensions. Gemini used a constrained ordinal schema, temperature zero, minimal thinking, and optional storage disabled. Responses were matched to opaque positions and validated for type and range. Jev validly assessed 1,170 of 2,364 sessions (49.49\%). The 427 valid Gemini assessments (18.06\%) all overlap Jev coverage. Any record without a valid external score for its comparison retains its local midrank. Both comparisons use the full local corpus and evaluate outcomes on all 1,522 questions.

\subsection{Evaluation Metrics}
Let $E_{hq}$ be the nonempty annotated target set for question $q$ in history $h$, and let $T_h$ be the committed state. Complete retention is $\mathbf{1}[E_{hq}\subseteq T_h]$, and any-support retention is $\mathbf{1}[E_{hq}\cap T_h\ne\emptyset]$. Micro rates pool questions and macro rates average history-specific complete rates. In SubtleMemory, the short-evidence denominator counts unique annotated gold sessions with token cost at or below the first quartile of their history's session costs. LoCoMo uses the predefined short-turn subset. Temporal questions use benchmark categories and multi-evidence questions have at least two annotated target records. All SubtleMemory questions meet the latter criterion. These metrics assess annotated evidence as an intermediate endpoint. Answer correctness requires a downstream reader evaluation.

\subsection{Retrieval Evaluation}
Queries enter after retention. We retrieve from $T_h$ using best matching 25 (BM25) with $k_1=1.2$ and $b=0.75$ \cite{robertson2009bm25}, normalized MiniLM cosine scores \cite{minilmcheckpoint}, and reciprocal rank fusion of both with constant 60 and one-based ranks \cite{cormack2009rrf}. The SubtleMemory dense encoder uses masked mean pooling and 256-token input truncation. Each retriever packs at most five whole records and skips overflow against $\lfloor0.05\sum_{r\in M_h}c(r)\rfloor$. A question succeeds if all annotated targets occur in the retrieved set. We report stored sets that remain inaccessible at this retrieval budget and paired gained and lost outcomes.

\subsection{Statistical Methodology}
\label{sec:stats}
The count improvement for observed count $N_1$ against baseline $N_0>0$ is $100(N_1-N_0)/N_0$. Percentage-point differences apply to history-macro percentages using full-precision rates. Paired wins, losses, and ties compare history-specific rates. The 95\% percentile intervals use 5,000 paired history bootstrap resamples with seed 417. Pairing retains correlated observations within histories. Local results are compared against Adapted Original LRE. Semantic intervals compare against the corresponding local anchor, usually Length-Neutralized LRE. With ten clusters, development exposure, correlated questions, and post-outcome selection, the intervals describe observed history-level variation. We report point estimates for retrieval and short-evidence preservation.
\section{Experimental Results}
\subsection{Principal Algorithmic Improvements}
At 20\% WordPiece capacity, Length + Temporal LRE preserves 87/1,522 complete target-session sets (5.72\%) versus 55/1,522 (3.61\%) for Adapted Original LRE, a relative gain of 58.18\%. The exploratory broad Jev setting at $\alpha=0.75$ preserves 85/1,522 (5.58\%), a relative gain of 54.55\% against the same baseline. Table~\ref{tab:principal} gives counts, pooled and macro rates, and paired intervals with their actual references. Figure~\ref{fig:overview} isolates the two extensions and their adapted-original reference. Table~\ref{tab:controls} gives the wider comparisons.

Adapted Original LRE and Length-Neutralized LRE preserve 55 sets each. Their corresponding temporal configurations preserve 72 and 87 sets, respectively. The paired macro interval for Length + Temporal LRE against Adapted Original LRE is $[0.74,3.43]$ percentage points. The unchanged pooled count for Length-Neutralized LRE conceals differences in state and history-level outcomes. Its local neutralization effect is much larger on LoCoMo, examined below.
\begin{table*}[tp]
\centering
\small
\caption{Principal SubtleMemory results at 20\% WordPiece capacity.}
\label{tab:principal}
\begin{tabularx}{\textwidth}{@{}Yrrrrr@{}}
\toprule
Method & Complete & Micro \% & Macro \% & 95\% CI (pp) & Rel. \% \\
\midrule
Adapted Original LRE & 55/1522 & 3.61 & 3.66 & [0.00, 0.00] & 0.00 \\
Length-Neutralized LRE & 55/1522 & 3.61 & 3.69 & [-0.60, 0.75] & 0.00 \\
Temporal LRE & 72/1522 & 4.73 & 4.79 & [-0.14, 2.42] & +30.91 \\
Length + Temporal LRE & 87/1522 & 5.72 & 5.83 & [0.74, 3.43] & +58.18 \\
Length-Neutralized LRE + Jev (Broad, $\alpha=0.50$) & 69/1522 & 4.53 & 4.59 & [-0.32, 2.16] & +25.45 \\
Length-Neutralized LRE + Jev (Broad, $\alpha=0.75$) & 85/1522 & 5.58 & 5.61 & [0.60, 3.16] & +54.55 \\
\bottomrule
\end{tabularx}
\par\medskip\parbox{\textwidth}{\footnotesize Relative count change uses Adapted Original LRE. The 95\% paired macro intervals use Adapted Original LRE for local methods and Length-Neutralized LRE for Jev methods. The $\alpha=0.75$ interval is descriptive after selection.}
\end{table*}

\subsection{Jev-Assisted Memory Selection}
The prespecified broad Jev combination at $\alpha=0.50$ preserves 69/1,522 sets versus 55/1,522 for Length-Neutralized LRE, a 25.45\% relative increase. It recovers 53 sets and loses 39. Five histories improve, four decline, and one ties, yielding a history-macro change of +0.90 percentage points with a paired interval of $[-0.32,2.16]$. At $\alpha=0.75$, seven histories improve, one declines, and two tie against Length-Neutralized LRE. The paired macro interval of $[0.60,3.16]$ percentage points is descriptive because the setting was selected after observing outcomes. The two weights apply to the same broad assessed population. At $\alpha=0.25$, the count is 63 at 20\%, giving context for the variation across weights.

The equal-coverage comparison in Table~\ref{tab:matched} uses the same 427 sessions for both models (18.06\% of 2,364), compared with the 1,170-session broad Jev coverage (49.49\%).
\begin{table*}[tp]
\centering
\footnotesize
\caption{Matched model and score controls at 20\% capacity and $\alpha=0.50$.}
\label{tab:matched}
\begin{tabularx}{\textwidth}{@{}Yrrrrrr@{}}
\toprule
Method & Complete & Micro \% & Macro \% & $\Delta$ pp & 95\% CI (pp) & W/L/T \\
\midrule
Length-Neutralized LRE without Semantic Adjustment & 55/1522 & 3.61 & 3.69 & 0.00 & [0.00, 0.00] & 0/0/10 \\
Length-Neutralized LRE + Jev & 50/1522 & 3.29 & 3.28 & -0.42 & [-1.40, 0.66] & 3/6/1 \\
Length-Neutralized LRE + Gemini & 56/1522 & 3.68 & 3.68 & -0.02 & [-1.30, 1.48] & 4/5/1 \\
Length-Neutralized LRE + Gemini and Jev & 54/1522 & 3.55 & 3.55 & -0.15 & [-1.39, 1.39] & 3/6/1 \\
Observable-Feature Control & 57/1522 & 3.75 & 3.74 & 0.04 & [-0.86, 1.13] & 3/7/0 \\
Deterministic Random-Score Control & 64/1522 & 4.20 & 4.22 & 0.53 & [-0.62, 1.65] & 4/3/3 \\
\bottomrule
\end{tabularx}
\par\medskip\parbox{\textwidth}{\footnotesize Matched adjustments use the common 427-session subset. The two controls reuse that coverage without model inference. Macro differences and paired wins/losses/ties (W/L/T) use the unadjusted Length-Neutralized LRE state as reference. All 1,522 questions contribute.}
\end{table*}

\subsection{LoCoMo Length-Neutralization Results}
On the exposed LoCoMo development histories, Length-Neutralized LRE preserves 601/1,527 sets against 525/1,527 for Adapted Original LRE and raises the history macro from 34.05\% to 39.14\% (+5.09 percentage points). The pooled micro rate increases by 4.98 percentage points. Nine histories improve and one ties. The paired interval is $[3.17,7.04]$ percentage points. Table~\ref{tab:locomo} shows the short-turn, temporal, and multi-evidence gains and the 71 originally complete sets lost. The corresponding Length + Temporal LRE count is 585 and the Temporal LRE count is 516. Thus the temporal exchange did not improve the LoCoMo Length-Neutralized LRE count in this development comparison.

The token cap is used almost fully by both local baselines. Adapted Original LRE retains 687 turns at 35,859 tokens and Length-Neutralized LRE retains 874 turns at 35,852 tokens, against an aggregate cap of 35,872. The summed raw bytes decrease from 152,189 to 150,527 and the summed compressed bytes increase from 116,168 to 121,192. In a separate unit-budget diagnostic, the Adapted Original LRE scorer retains 1,179 turns and preserves 789 sets at 56,370 tokens. That larger token footprint illustrates the effect of changing the capacity unit.
\begin{table}[tbp]
\centering
\small
\caption{LoCoMo length neutralization on ten development histories.}
\label{tab:locomo}
\begin{tabularx}{\columnwidth}{@{}Yrr@{}}
\toprule
Metric & Original & Neutralized \\
\midrule
Complete sets & 525/1527 & 601/1527 \\
Pooled micro (\%) & 34.38 & 39.36 \\
History macro (\%) & 34.05 & 39.14 \\
Macro change (pp) & 0.00 & 5.09 \\
95\% paired macro CI (pp) & [0.00, 0.00] & [3.17, 7.04] \\
History wins/losses/ties & 0/0/10 & 9/0/1 \\
Retained short evidence turns & 24/373 & 113/373 \\
Complete temporal sets & 175/320 & 200/320 \\
Complete multi-evidence sets & 60/405 & 80/405 \\
Recovered complete sets & 0 & 147 \\
Lost complete sets & 0 & 71 \\
\bottomrule
\end{tabularx}
\par\medskip\parbox{\columnwidth}{\footnotesize Original denotes Adapted Original LRE and Neutralized denotes Length-Neutralized LRE. Both use 20\% capacity. Changes, transitions and the paired interval use Adapted Original LRE as reference.}
\end{table}

\begin{figure*}[tp]
\centering
\resizebox{.82\textwidth}{!}{\begin{tikzpicture}[x=1pt,y=1pt,every node/.style={font=\figfont{16},text=FigInk}]
  \path[use as bounding box] (0,0) rectangle (760,296);
  \fill[FigSlate] (30,271) rectangle +(16,12);
  \node[anchor=west] at (51,277) {Length-Neutralized LRE};
  \fill[FigPurple] (315,271) rectangle +(16,12);
  \node[anchor=west] at (336,277)
    {Length-Neutralized LRE + Jev (Broad, $\alpha=0.50$)};
  \node[anchor=east,font=\figfont{17}\bfseries] at (91,217) {BM25};
  \node[anchor=east,font=\figfont{17}\bfseries] at (91,156) {MiniLM};
  \node[anchor=east,font=\figfont{17}\bfseries] at (91,95) {Hybrid};
  \begin{axis}[
    access axis,at={(103pt,56pt)},width=628pt,height=193pt,
    xmin=0,xmax=80,xtick={0,20,40,60,80},ymin=0,ymax=193,
    xlabel={Complete annotated evidence sets retrieved},
  ]
    \addplot[xbar,bar width=20pt,bar shift=0pt,draw=none,fill=FigSlate]
      coordinates {(37,172) (27,111) (32,50)};
    \addplot[xbar,bar width=20pt,bar shift=0pt,draw=none,fill=FigPurple]
      coordinates {(60,150) (51,89) (57,28)};
  \end{axis}
\end{tikzpicture}}
\caption{Complete annotated sets retrieved from SubtleMemory at 20\% memory capacity. The two methods are compared across all 1,522 questions using up to five retrieval slots and a token ceiling of 5\% of full-history WordPieces.}
\label{fig:retrieval}
\par\medskip
\centering
\resizebox{.82\textwidth}{!}{\begin{tikzpicture}[x=1pt,y=1pt,every node/.style={font=\figfont{16},text=FigInk}]
  \path[use as bounding box] (0,0) rectangle (760,155);
  \node[anchor=east,font=\figfont{17}\bfseries] at (289,124)
    {Length-Neutralized LRE};
  \node[anchor=east,font=\figfont{17}\bfseries] at (289,82)
    {Length-Neutralized LRE + Jev};
  \node[anchor=east,text=FigSlate] at (289,63) {Broad, $\alpha=0.50$};
  \begin{axis}[
    access axis,at={(300pt,53pt)},width=435pt,height=90pt,
    xmin=0,xmax=100,xtick={0,25,50,75,100},ymin=0,ymax=90,
    xlabel={Unique annotated short sessions preserved},
  ]
    \addplot[xbar,bar width=20pt,bar shift=0pt,draw=none,fill=FigSlate]
      coordinates {(31,71)};
    \addplot[xbar,bar width=20pt,bar shift=0pt,draw=none,fill=FigPurple]
      coordinates {(88,29)};
  \end{axis}
\end{tikzpicture}}
\caption{Short evidence preserved under the 20\% SubtleMemory cap. Length-Neutralized LRE is compared with its broad Jev extension at $\alpha=0.50$. Rates use the 599 unique gold sessions at or below the first-quartile session cost within their respective histories.}
\label{fig:short}
\end{figure*}

\subsection{Hybrid Retrieval Accessibility}
At 20\% memory capacity, with up to five records and 5\% of full-history WordPieces per query, broad Jev at $\alpha=0.50$ increases hybrid retrieval from 32/1,522 complete sets (2.10\%) to 57/1,522 (3.75\%), up 78.13\% relative to Length-Neutralized LRE. Of the 69 sets present in this Jev state, 12 remain inaccessible to the hybrid retriever under the cap, compared with 23 of 55 for Length-Neutralized LRE. There are 46 gained and 21 lost hybrid outcomes in the paired question-level comparison. BM25 improves from 37 to 60, and MiniLM from 27 to 51 (Figure~\ref{fig:retrieval} and Table~\ref{tab:access}). The extended retrieval results in Appendix~\ref{app:extended} include the separate exploratory $\alpha=0.75$ setting and the local and matched methods. On LoCoMo, the BM25 complete count stays at 356 despite the storage increase, while hybrid moves from 370 to 379. Retention and access can therefore move by different amounts under a fixed retrieval allowance.

\subsection{Short-Evidence Preservation}
At 20\% WordPiece capacity, broad Jev at $\alpha=0.50$ preserves 88/599 unique short gold sessions (14.69\%) versus 31/599 (5.18\%) for Length-Neutralized LRE, a relative gain of 183.87\% (Table~\ref{tab:access} and Figure~\ref{fig:short}). Broad Jev at exploratory $\alpha=0.75$ preserves 120/599, the Observable Length Control preserves 118/599, and Shortest-First preserves 598/599 (Table~\ref{tab:subgroups}). Each retained short session counts once even if it supports several questions.

\begin{table}[tbp]
\centering
\small
\caption{Retrieval and short-evidence preservation for Length-Neutralized LRE (Local) and Length-Neutralized LRE + Jev (Jev, broad coverage, $\alpha=0.50$).}
\label{tab:access}
\setlength{\tabcolsep}{2pt}
\begin{tabularx}{\columnwidth}{@{}Yrrrrrr@{}}
\toprule
& & \multicolumn{2}{c}{Local} & \multicolumn{2}{c}{Jev} & \\
\cmidrule(lr){3-4}\cmidrule(lr){5-6}
Endpoint & $N$ & Count & \% & Count & \% & Rel. \% \\
\midrule
BM25 & 1522 & 37 & 2.43 & 60 & 3.94 & +62.16 \\
MiniLM & 1522 & 27 & 1.77 & 51 & 3.35 & +88.89 \\
Hybrid & 1522 & 32 & 2.10 & 57 & 3.75 & +78.13 \\
Short evidence & 599 & 31 & 5.18 & 88 & 14.69 & +183.87 \\
\bottomrule
\end{tabularx}
\par\medskip\parbox{\columnwidth}{\footnotesize Memory capacity is 20\%. The three retrieval rows count questions under five slots and 5\% retrieval capacity. The final row counts unique annotated short sessions.}
\end{table}

\begin{figure*}[tp]
\centering
\resizebox{.89\textwidth}{!}{\begin{tikzpicture}[x=1pt,y=1pt,every node/.style={font=\figfont{16},text=FigInk}]
  \path[use as bounding box] (0,0) rectangle (760,642);
  \node[anchor=west,font=\figfont{24}\bfseries] at (10,621) {(A)};
  \node[anchor=west,font=\figfont{20}\bfseries] at (61,621)
    {LRE Enhancement Comparison};
  \begin{axis}[capacity axis,at={(81pt,387pt)},anchor=south west,
               ymax=250,ytick={0,50,100,150,200,250}]
    \capacityLRESeries
  \end{axis}
  \node[anchor=west,font=\figfont{24}\bfseries] at (10,295) {(B)};
  \node[anchor=west,font=\figfont{20}\bfseries] at (61,295)
    {Comprehensive Control Comparison};
  \begin{axis}[capacity axis,at={(81pt,61pt)},anchor=south west,
               ymax=750,ytick={0,150,300,450,600,750}]
    \capacityLRESeries
    \addplot[shortest plot] coordinates {(10,123) (20,353) (30,550) (40,695)};
    \addlegendentry{Shortest-First}
    \addplot[centroid plot] coordinates {(10,16) (20,74) (30,163) (40,244)};
    \addlegendentry{TF--IDF Centroid}
    \addplot[per token plot] coordinates {(10,28) (20,84) (30,159) (40,256)};
    \addlegendentry{Relevance per Token}
    \addplot[length control plot] coordinates {(20,103)};
    \addlegendentry{\shortstack[l]{Observable Length Control\\Broad, $\alpha=0.50$}}
  \end{axis}
\end{tikzpicture}}
\caption{Capacity sensitivity on 1,522 SubtleMemory questions. Panel (A) focuses on the LRE variants. Panel (B) adds Shortest-First, TF--IDF Centroid, Relevance per Token, and Observable Length Control (Broad). The panels use different vertical ranges, each starting at zero. Isolated markers denote methods measured only at 20\%.}
\label{fig:capacity}
\end{figure*}
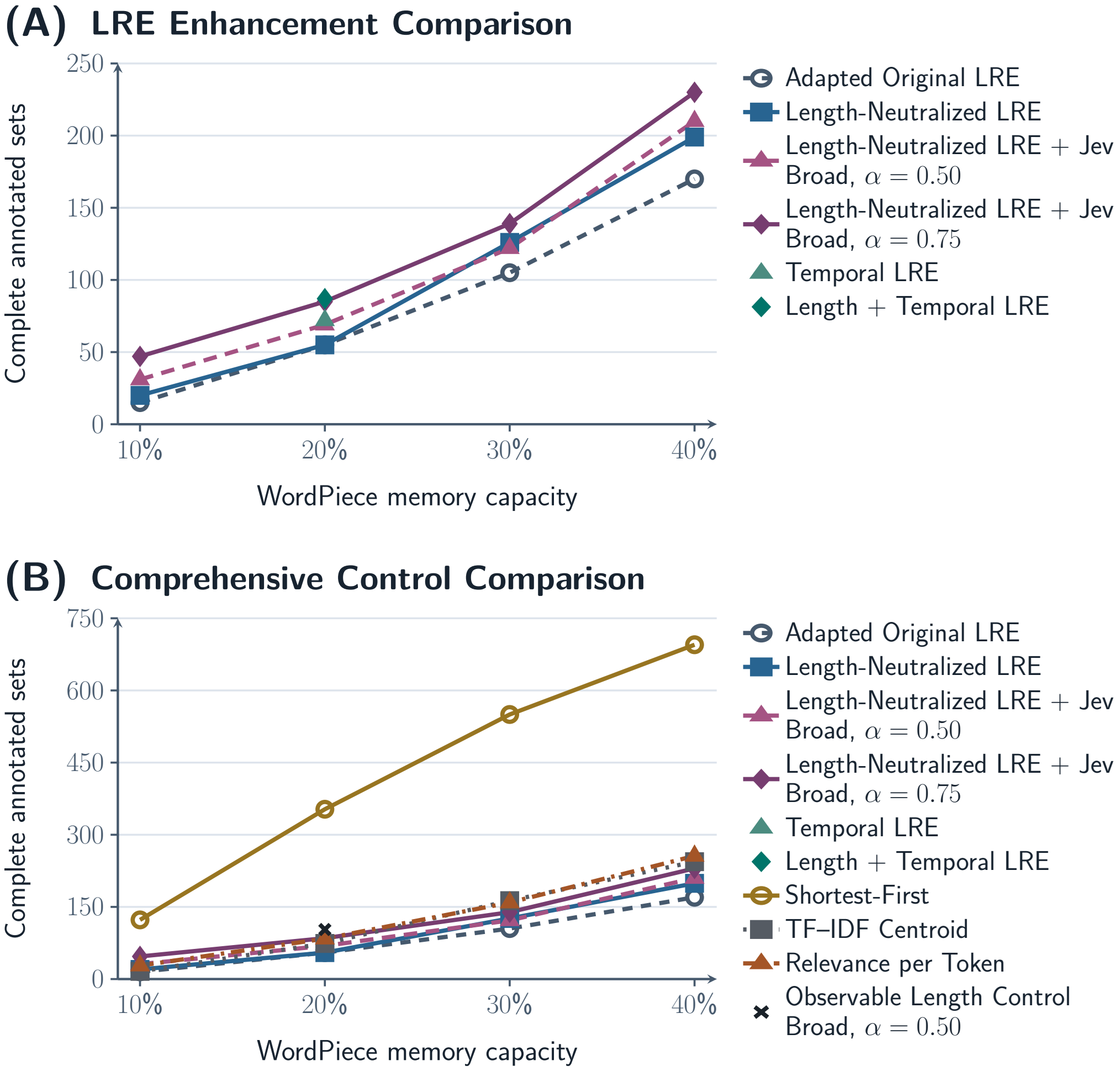

\subsection{Memory Capacity Sensitivity}
Table~\ref{tab:capacity} reports the focal capacity points. Panel (A) of Figure~\ref{fig:capacity} compares LRE variants, and Panel (B) adds the broader local controls and the same-coverage length diagnostic. Broad Jev at $\alpha=0.75$ exceeds the pooled count for Length-Neutralized LRE at all four recorded capacities. The primary $\alpha=0.50$ trails Length-Neutralized LRE at 30\% (122 versus 126) and exceeds it at the other three measured capacities. Shortest-first preserves substantially more sets at all four budgets, and the broad length control is shown at its measured 20\% budget. The isolated Temporal LRE and Length + Temporal LRE points correspond to their sole measured capacity of 20\%.
\begin{table*}[tp]
\centering
\small
\caption{SubtleMemory memory capacity sensitivity.}
\label{tab:capacity}
\setlength{\tabcolsep}{3pt}
\begin{tabularx}{\textwidth}{@{}rYlrrrr@{}}
\toprule
Cap \% & Method & Configuration & Complete & Micro \% & Macro \% & 95\% CI (pp) \\
\midrule
10 & Adapted Original LRE & \textemdash & 15/1522 & 0.99 & 1.02 & [0.00, 0.00] \\
10 & Length-Neutralized LRE & \textemdash & 20/1522 & 1.31 & 1.36 & [0.08, 0.62] \\
10 & Length-Neutralized LRE + Jev & Broad, $\alpha=0.50$ & 31/1522 & 2.04 & 2.06 & [0.18, 1.28] \\
10 & Length-Neutralized LRE + Jev & Broad, $\alpha=0.75$ & 47/1522 & 3.09 & 3.10 & [0.98, 2.49] \\
10 & Shortest-First & \textemdash & 123/1522 & 8.08 & 8.04 & [5.97, 8.02] \\
20 & Adapted Original LRE & \textemdash & 55/1522 & 3.61 & 3.66 & [0.00, 0.00] \\
20 & Length-Neutralized LRE & \textemdash & 55/1522 & 3.61 & 3.69 & [-0.60, 0.75] \\
20 & Length-Neutralized LRE + Jev & Broad, $\alpha=0.50$ & 69/1522 & 4.53 & 4.59 & [-0.32, 2.16] \\
20 & Length-Neutralized LRE + Jev & Broad, $\alpha=0.75$ & 85/1522 & 5.58 & 5.61 & [0.60, 3.16] \\
20 & Shortest-First & \textemdash & 353/1522 & 23.19 & 23.04 & [16.87, 21.83] \\
20 & Temporal LRE & \textemdash & 72/1522 & 4.73 & 4.79 & [-0.14, 2.42] \\
20 & Length + Temporal LRE & \textemdash & 87/1522 & 5.72 & 5.83 & [0.74, 3.43] \\
30 & Adapted Original LRE & \textemdash & 105/1522 & 6.90 & 6.97 & [0.00, 0.00] \\
30 & Length-Neutralized LRE & \textemdash & 126/1522 & 8.28 & 8.30 & [0.40, 2.32] \\
30 & Length-Neutralized LRE + Jev & Broad, $\alpha=0.50$ & 122/1522 & 8.02 & 8.03 & [-1.79, 1.37] \\
30 & Length-Neutralized LRE + Jev & Broad, $\alpha=0.75$ & 139/1522 & 9.13 & 9.17 & [-0.20, 2.00] \\
30 & Shortest-First & \textemdash & 550/1522 & 36.14 & 36.01 & [25.58, 32.48] \\
40 & Adapted Original LRE & \textemdash & 170/1522 & 11.17 & 11.25 & [0.00, 0.00] \\
40 & Length-Neutralized LRE & \textemdash & 199/1522 & 13.07 & 13.15 & [-0.02, 4.13] \\
40 & Length-Neutralized LRE + Jev & Broad, $\alpha=0.50$ & 210/1522 & 13.80 & 13.78 & [-0.55, 1.84] \\
40 & Length-Neutralized LRE + Jev & Broad, $\alpha=0.75$ & 230/1522 & 15.11 & 15.17 & [0.59, 3.47] \\
40 & Shortest-First & \textemdash & 695/1522 & 45.66 & 45.50 & [30.47, 37.46] \\
\bottomrule
\end{tabularx}
\par\medskip\parbox{\textwidth}{\footnotesize Macro intervals use Length-Neutralized LRE for fusion and Adapted Original LRE for local methods. Temporal LRE and Length + Temporal LRE were measured only at 20\%.}
\end{table*}

\subsection{Semantic Model Comparison and Ablation}
At 20\% capacity and prespecified $\alpha=0.50$, the local Length-Neutralized LRE baseline preserves 55/1,522 complete sets, matched Jev 50/1,522, matched Gemini 56/1,522, and mean-score fusion 54/1,522 (Table~\ref{tab:matched}). Their paired macro intervals against the local baseline span zero. The matched comparison provides no statistically supported improvement over that baseline. Effects and equivalence remain unresolved. The matched Observable-Feature Control preserves 57 sets, and the Deterministic Random-Score Control preserves 64, numerically above all three semantic arms. The reported intervals compare each arm with the local baseline. The numerical differences against the random-score control lack a direct paired comparison, and a single pseudorandom assignment is insufficient to establish a general advantage for random score adjustment.

At broad coverage, using Adapted Original LRE as the Jev anchor yields 40/1,522 complete sets at $\alpha=0.50$, compared with 69/1,522 using the length-neutralized anchor. The post-outcome Observable Length Control preserves 103/1,522 at the same coverage and weight. Shortest-First preserves 353/1,522. Both controls exceed Length + Temporal LRE (87/1,522) and broad Jev at either highlighted weight. Relevance per Token preserves 84/1,522. Table~\ref{tab:controls} gives the wider comparison.

In the original LongMemEval-S development diagnostic at 20\% capacity, Adapted Original LRE, Length-Neutralized LRE, Temporal LRE, Length + Temporal LRE, and TF--IDF Centroid preserve 8, 9, 12, 13, and 27 of 101 complete sets, respectively. The diagnostic uses a provenance-group-held-out split from the original benchmark, whose filler sessions have mixed provenance. In the separate 500-history audit, all 56 assistant-category positive rows came from ShareGPT or UltraChat, while all 892 other gold rows came from the residual source class. Source, role, writing style, and question difficulty are intertwined, constraining interpretation of this diagnostic.

\section{Discussion}
\paragraph{Length, token cost, and joint retention.}
Adapted Original LRE uses length in its fitted score and charges each selected record its full WordPiece cost. Length neutralization removes the explicit score term while leaving costs in place. At the 20\% SubtleMemory cap, Adapted Original LRE retains 318 sessions, Length-Neutralized LRE 360, Temporal LRE 359, and Length + Temporal LRE 405. Broad Jev retains 423 at $\alpha=0.50$ and 470 at $\alpha=0.75$, while Observable Length Control retains 531 and Shortest-First 828 (Table~\ref{tab:subgroups}). At similar total token occupancy, prioritizing shorter records can preserve more sessions and create more opportunities to retain all targets of a question. Every SubtleMemory question requires multiple sessions for completeness under the annotation rule. Which records survive still matters, as the two local baselines preserve the same pooled count despite different retained-session totals. The proposed changes improve the adapted LRE baseline in the reported comparisons. The stronger length controls show why record cost and the number of retained records deserve explicit attention when evaluating a relevance policy.

\paragraph{Dataset-dependent rankings and temporal attribution.}
Length + Temporal LRE gives the highest complete count among the local LRE variants on SubtleMemory. Length-Neutralized LRE alone leads those variants on LoCoMo, where Shortest-First also trails Adapted Original LRE. TF--IDF Centroid leads the evaluated LRE variants in the LongMemEval-S diagnostic. Differences in evidence distribution, session and turn lengths, record granularity, temporal cue density, and multi-record support requirements could explain the changes in ranking. Dataset construction, annotation practices, and source provenance could also affect which signals work well. These are hypotheses. SubtleMemory informed exploratory weight and control selection, LoCoMo was previously exposed during development, and the LongMemEval-S split serves as a provenance-confounded development diagnostic. The resulting rankings have uncertain generalizability beyond the evaluated datasets.

The comparison between temporal configurations changes both the initial state and the relevance signal supplied to candidate generation. Its gains therefore characterize the joint configuration. Reweighting the temporal dimension in the matched Jev score is a scoring ablation. It leaves temporal record exchange untested in combination with semantic fusion.

\paragraph{Semantic scoring, length, and visibility.}
The broad Jev results quantify how supplementing the local ranking changes retention and retrieval at the observed coverage. At matched coverage, the smaller and mixed differences leave provider-specific and joint benefits uncertain. The robustness of the semantic signal remains uncertain.

The short-evidence gain could reflect semantic relevance, preference for concise records, greater visibility of those records, an increase in retained-session count, or interactions between local and external scores and the benchmark's evidence distribution. The length controls show that record length is an important competing explanation. Under the 650-byte message limit, a shorter session may expose a larger fraction of its content. Source screening, message fit, and provider coverage also determine which sessions can receive an external adjustment. Visibility effects remain unknown. Semantic relevance and record length remain confounded.

\paragraph{Evidence access and downstream validity.}
Complete retention makes an annotated set available to a retriever. Bounded retrieval measures whether the retriever returns all those targets under slot and token constraints, and short-evidence preservation measures whether individual short gold sessions survive. Retained records compete for retrieval slots and some correct answers may require only part of an annotated set. The observed changes measure evidence availability and access. The experiments did not measure answer accuracy. Effects on user utility and sequential performance in a live agent remain open.

\section{Conclusion}
We evaluated length neutralization, temporal budget reallocation, and semantic decision-assisted scoring as extensions to Learned Relevance Eviction under a whole-record WordPiece budget. At 20\% capacity on SubtleMemory, Length + Temporal LRE raises complete retention from 55 to 87 of 1,522 sets (+58.18\% relative to Adapted Original LRE). On the previously exposed LoCoMo histories, length neutralization alone leads the LRE variants and raises history-macro retention from 34.05\% to 39.14\% (+5.09 percentage points). The LongMemEval-S diagnostic favors the TF--IDF Centroid control over the LRE variants. The rankings motivate testing policies that adapt retention priorities to record costs and evidence structure.

On SubtleMemory, exploratory broad Jev at $\alpha=0.75$ preserves 85 of 1,522 complete sets versus 55 for Adapted Original LRE (+54.55\%). At the prespecified $\alpha=0.50$, broad Jev raises bounded hybrid retrieval from 32 to 57 of 1,522 sets (+78.13\%) and short-evidence preservation from 31 to 88 of 599 sessions (+183.87\%), both relative to Length-Neutralized LRE. Stronger length controls and inconclusive matched comparisons leave the incremental contribution of semantic assessment unresolved. These results establish gains in measured evidence endpoints within the reported comparisons. Their downstream value remains to be tested.

\begin{samepage}
This study is part of an ongoing research program on adaptive memory eviction. Additional experiments are planned to further investigate and extend the findings reported in this paper.\par
\end{samepage}

\begingroup
\raggedright

\endgroup
\appendix
\setlength{\baselineskip}{12.8pt}
\section{Algorithms and Temporal Candidate Configuration}
\label{app:algorithms}
Algorithms~\ref{alg:select}--\ref{alg:jev} specify the shared selector and the two extensions. All scoring uses frozen fitted objects. Assessment views and their validated values may be prepared before selection. The selector's output is a subsequence of original records.

\begin{algorithm}[H]
\caption{Stable whole-record token selection}\label{alg:select}
\small
\begin{algorithmic}[1]
\Require Ordered records $M$, scores $s$,
\Statex \hspace{\algorithmicindent}positive costs $c$, cap $B$
\State $T\gets\emptyset$ and $R\gets B$
\For{index $i$ in ascending order of the key $(-s_i,i)$}
  \If{$c_i\le R$}
    \State $T\gets T\cup\{i\}$ and $R\gets R-c_i$
  \EndIf
\EndFor
\State \Return records indexed by $T$ in original order
\end{algorithmic}
\end{algorithm}

\begin{algorithm*}[tp]
\caption{Length + Temporal LRE at 20\% capacity}\label{alg:lt}
\small
\begin{algorithmic}[1]
\Require History $M$, frozen fit and tokenizer
\State Compute $c$, $B_{20}$ and $p_2$ by Equations~\eqref{eq:budget} and \eqref{eq:neutral}
\State $T_0\gets\Select(p_2,B_{20})$ and $S\gets B_{20}-\sum_{i\in T_0}c_i$
\State Generate ordered one-for-one and other actions using $M,T_0,c,p_2,p_2$
\State $L\gets$ interleave the first 16 actions from each list
\State $\mathcal A^\star\gets\emptyset$ and $V^\star\gets0$
\For{index tuples from $L$, in increasing size 1--3, then lexicographically}
  \If{the actions are compatible and $\sum_a\delta(a)\le S$}
    \State $V\gets$ sum of their per-action rounded temporal utilities
    \If{$V>V^\star$}
       \State $\mathcal A^\star\gets$ tuple's actions and $V^\star\gets V$
    \EndIf
  \EndIf
\EndFor
\State \Return $(T_0\setminus\bigcup_{a\in\mathcal A^\star}D_a)\cup\bigcup_{a\in\mathcal A^\star}A_a$ in original order
\end{algorithmic}
\end{algorithm*}

\begin{algorithm*}[tp]
\caption{Length-Neutralized LRE + Jev}\label{alg:jev}
\small
\begin{algorithmic}[1]
\Require History $M$, frozen fit and tokenizer, weight $\alpha$, Jev assessments
\State Compute $c$, $B_b$, and $p_2$ by Equations~\eqref{eq:budget} and \eqref{eq:neutral}
\State Compute within-history $q_2$ by Equation~\eqref{eq:blend} and initialize $s\gets q_2$
\For{assessed record with a valid typed response and matching submitted position}
  \State Compute $g_J$ from the three in-range dimensions using Equation~\eqref{eq:jev}
  \State $s_i\gets q_{2,i}+\alpha(g_{J,i}-q_{2,i})$
\EndFor
\State \Return $\Select(s,B_b)$ \Comment{Missing or invalid records keep $q_2$}
\end{algorithmic}
\end{algorithm*}

\subsection{Channels and Group Formation}
With binary-input English-stopword TF--IDF capped at 8,192 features, let $o_i$ be maximum cosine to an initially retained record, suppressing self-overlap. Empty text uses an \texttt{empty record} placeholder for this vectorizer. Let $f_i=\min(8,\#\text{unique factual markers})/8$. Factual markers include numeric expressions, negation, exclusivity, and change terms. For the set $V_i$ of present lexical terms, define
\begin{align}
 \operatorname{rare}_i &=
 \frac{1}{\max(1,|V_i|)}\notag\\
 &\quad{}\times
 \sum_{v\in V_i}\frac{\operatorname{clip}(\log((n+1)/(\mathrm{df}_v+1)),0,3)}{3},\notag\\
 \ell_i &=0.45\operatorname{rare}_i+0.30f_i+0.25(1-o_i).
\end{align}
Here $\mathrm{df}_v$ is document frequency within the history.

The channel vector is $(R_i,E_i,\ell_i,1-o_i,\tau_i,N_i,H_i)$, where $R_i$ and $N_i$ rank the supplied original and neutral score channels, $E_i$ ranks $(0.25+p_i)/c_i$ with $p_i$ the supplied original-channel score, and
\[
 \begin{aligned}
 H_i={}&0.30R_i+0.14E_i+0.22\ell_i\\
      &+0.14(1-o_i)+0.10\tau_i+0.10N_i .
 \end{aligned}
\]
Ranks here are stable ascending ordinal positions linearly spaced from zero to one, with lower index first on equal inputs. This differs from the tied midranks used for fusion. Each channel shortlists up to 14 discarded records. Donor shortlists use descending keys $(-R_i,c_i,-\ell_i,o_i,-\tau_i,-N_i,-H_i)$. Shortlist ties favor lower index. Use all shortlisted singletons and within-channel pairs and triples among the first eight. Recipient grouping also considers up to the three strongest cosine neighbors in the union of shortlisted recipients. Neighbors are sorted by descending cosine, then absolute index distance and index. From those with cosine at least 0.1, add groups containing the seed plus the closest one or two. Deduplicate and sort groups lexicographically. The empty donor group is allowed. An empty retained or discarded side exits candidate generation.

\subsection{Action Streams and Feasibility}
Cross the donor and recipient groups and retain pairs with $\delta\le S$. Each channel utility is its sum over additions minus removals. Subtract $0.12\delta/\max(1,\operatorname{median}c)$ from the efficiency utility and $0.04\max(\delta,0)/\max(1,\operatorname{median}c)$ from the mixture utility. Partition the actions into one-for-one and other actions. Each partition has stable descending streams in mixture, original, efficiency, lexical, novelty, temporal, and neutral order, each limited to its first 192 pairs. The other partition adds mixture-ordered streams stratified by donor and recipient size $(1,2)$, $(2,1)$, $(2,2)$, $(0,1)$, $(1,3)$, $(3,1)$, $(3,3)$ in that order. Interleave streams by rank, keeping distinct actions and allowing each record to be used at most 1, then 2, then 32 times per direction across the accumulated list. Each partition stops after 32 actions. Selected action utilities are rounded to ten decimal places. The execution list interleaves the first 16 of each partition.

\begin{table*}[!tp]
\renewcommand{\arraystretch}{0.94}
\begingroup
\centering
\small
\caption{Extended controls and ablations at 20\% capacity, with unrestricted full-memory ceilings.}
\label{tab:controls}
\setlength{\tabcolsep}{2.5pt}
\renewcommand{\arraystretch}{1.05}
\begin{tabularx}{\textwidth}{@{}Ylrrrrr@{}}
\toprule
Method & Configuration & Complete & Micro \% & Macro \% & 95\% CI (pp) & W/L/T \\
\midrule
\multicolumn{7}{@{}l}{\textbf{SubtleMemory}} \\
TF--IDF Centroid & \textemdash & 74/1522 & 4.86 & 4.95 & [-0.33, 2.65] & 8/2/0 \\
Shortest-First & \textemdash & 353/1522 & 23.19 & 23.04 & [16.87, 21.83] & 10/0/0 \\
Relevance per Token & \textemdash & 84/1522 & 5.52 & 5.54 & [1.17, 2.53] & 8/0/2 \\
Observable-Feature Control & Matched, $\alpha=0.50$ & 57/1522 & 3.75 & 3.74 & [-0.86, 1.13] & 3/7/0 \\
Deterministic Random-Score Control & Matched, $\alpha=0.50$ & 64/1522 & 4.20 & 4.22 & [-0.62, 1.65] & 4/3/3 \\
Observable-Feature Control & Broad, $\alpha=0.50$ & 63/1522 & 4.14 & 4.15 & [-0.99, 1.89] & 6/4/0 \\
Deterministic Random-Score Control & Broad, $\alpha=0.50$ & 64/1522 & 4.20 & 4.14 & [-1.02, 1.90] & 6/4/0 \\
Observable Length Control & Broad, $\alpha=0.50$ & 103/1522 & 6.77 & 6.73 & [1.54, 4.43] & 9/1/0 \\
Adapted Original LRE + Jev & Broad, $\alpha=0.50$ & 40/1522 & 2.63 & 2.65 & [-2.03, -0.00] & 3/7/0 \\
Jev with Temporal Reweighting & Matched, $\alpha=0.50$ & 50/1522 & 3.29 & 3.28 & [-1.41, 0.66] & 3/6/1 \\
Full Memory & \textemdash & 1522/1522 & 100.00 & 100.00 & [95.62, 97.11] & 10/0/0 \\
\addlinespace
\multicolumn{7}{@{}l}{\textbf{LoCoMo}} \\
TF--IDF Centroid & \textemdash & 101/1527 & 6.61 & 6.50 & [-29.87, -25.43] & 0/10/0 \\
Shortest-First & \textemdash & 145/1527 & 9.50 & 9.29 & [-28.02, -21.28] & 0/10/0 \\
Relevance per Token & \textemdash & 511/1527 & 33.46 & 33.13 & [-4.41, 2.96] & 3/6/1 \\
Boosted-Tree Relevance Scoring & \textemdash & 422/1527 & 27.64 & 27.88 & [-8.30, -3.72] & 1/9/0 \\
Temporal LRE & \textemdash & 516/1527 & 33.79 & 33.68 & [-1.57, 1.02] & 3/6/1 \\
Length + Temporal LRE & \textemdash & 585/1527 & 38.31 & 38.30 & [1.58, 6.90] & 8/2/0 \\
Full Memory & \textemdash & 1527/1527 & 100.00 & 100.00 & [63.69, 68.17] & 10/0/0 \\
\bottomrule
\end{tabularx}
\par\medskip\parbox{\textwidth}{\footnotesize Broad coverage comprises 1,170 eligible sessions with valid Jev assessments. Matched coverage comprises the common 427 sessions assessed by both providers. The broad observable and random-score controls are post-outcome diagnostics using the assessed sessions without additional inference. Full Memory is the unrestricted reference ceiling. Intervals and history wins/losses/ties (W/L/T) use Length-Neutralized LRE for the coverage controls and matched Jev reweighting, and Adapted Original LRE for its Jev extension and the local methods.}
\par\endgroup
\end{table*}

For compatible actions the donor sets are mutually disjoint, as are the recipient sets, and their domains are disjoint because they originate from opposite sides of $T_0$. Consequently
\begin{equation}
 \begin{aligned}
 \sum_{i\in T^\star}c_i
 &=\sum_{i\in T_0}c_i+\sum_{a\in\mathcal A^\star}\delta(a)\\
 &\le \sum_{i\in T_0}c_i+S=B_{20}.
 \end{aligned}
\end{equation}
The empty choice is feasible with value zero. Strict improvement when traversing the ordered tuples implements both tie-breaks. Final enumeration is $O(k^3)$ for $k\le32$ actions. Building candidates still entails dense overlap calculations and a product of donor and recipient groups. This complexity is separate from the final bounded search.
\section{Extended Comparisons}
\label{app:extended}
Table~\ref{tab:controls} places the focal policies against local and same-coverage controls. Shortest-First leads the budgeted controls on SubtleMemory and trails Adapted Original LRE on LoCoMo. Table~\ref{tab:subgroups} gives the short and temporal subgroup outcomes and the retained session and token totals. The model-assisted and shortest-first policies can retain very different numbers of records within essentially the same token cap.

\newpage
Tables~\ref{tab:retrieve-subtlememory} and \ref{tab:retrieve-locomo} give the full bounded-access comparison. The local temporal extension retrieves 69 complete sets with SubtleMemory hybrid retrieval from the 87 sets stored. Broad Jev at exploratory $\alpha=0.75$ retrieves 76 of 85 stored sets. These are separate from the retrieval improvement highlighted for the prespecified weight. LoCoMo shows a larger gap between stored and accessible sets under the same relative retrieval cap.

Tables~\ref{tab:grid-locomo} and \ref{tab:grid-subtlememory} give the additional capacity and fusion settings. The sensitivity patterns vary across local anchors and assessed populations. The dashes mark cells without a recorded observation.

\begin{table*}[tp]
\renewcommand{\arraystretch}{0.94}
\begingroup
\centering
\small
\caption{SubtleMemory subgroups and capacity usage at 20\%.}
\label{tab:subgroups}
\setlength{\tabcolsep}{3pt}
\begin{tabularx}{\textwidth}{@{}Ylrrrrr@{}}
\toprule
Method & Configuration & Any support & Short gold & Temporal & Tokens & Sessions \\
\midrule
Adapted Original LRE & \textemdash & 345/1522 & 8/599 & 12/396 & 456,619 & 318 \\
Length-Neutralized LRE & \textemdash & 397/1522 & 31/599 & 15/396 & 456,332 & 360 \\
Temporal LRE & \textemdash & 467/1522 & 36/599 & 37/396 & 449,224 & 359 \\
Length + Temporal LRE & \textemdash & 516/1522 & 61/599 & 51/396 & 452,149 & 405 \\
Length-Neutralized LRE + Jev & Broad, $\alpha=0.50$ & 499/1522 & 88/599 & 17/396 & 456,259 & 423 \\
Length-Neutralized LRE + Jev & Broad, $\alpha=0.75$ & 532/1522 & 120/599 & 15/396 & 456,415 & 470 \\
Observable Length Control & Broad, $\alpha=0.50$ & 593/1522 & 118/599 & 27/396 & 456,982 & 531 \\
Shortest-First & \textemdash & 786/1522 & 598/599 & 93/396 & 453,526 & 828 \\
\bottomrule
\end{tabularx}
\par\medskip\parbox{\textwidth}{\footnotesize The short endpoint is session-level. Any and temporal endpoints use questions. All SubtleMemory questions have multiple annotated sessions. The aggregate budget is 457,791 WordPieces including separators.}
\par\endgroup
\smallskip
\begingroup
\centering
\footnotesize
\caption{Extended SubtleMemory retrieval outcomes (1,522 questions). Local denotes Length-Neutralized LRE. Fusion uses $\alpha=0.50$ unless specified. Broad Jev uses 1,170 sessions and matched fusion uses 427.}
\label{tab:retrieve-subtlememory}
\setlength{\tabcolsep}{3pt}
\begin{tabularx}{\textwidth}{@{}Yrrrrll@{}}
\toprule
Method & Stored & BM25 & MiniLM & Hybrid & Inaccessible & Gain:loss \\
\midrule
Adapted Original LRE & 55 & 37 (2.43\%) & 25 (1.64\%) & 32 (2.10\%) & 18 / 30 / 23 & 0:0 / 0:0 / 0:0 \\
Length-Neutralized LRE & 55 & 37 (2.43\%) & 27 (1.77\%) & 32 (2.10\%) & 18 / 28 / 23 & 6:6 / 6:4 / 5:5 \\
Temporal LRE & 72 & 56 (3.68\%) & 45 (2.96\%) & 54 (3.55\%) & 16 / 27 / 18 & 33:14 / 31:11 / 32:10 \\
Length + Temporal LRE & 87 & 75 (4.93\%) & 56 (3.68\%) & 69 (4.53\%) & 12 / 31 / 18 & 53:15 / 42:11 / 49:12 \\
Local + Jev (Broad) & 69 & 60 (3.94\%) & 51 (3.35\%) & 57 (3.75\%) & 9 / 18 / 12 & 47:24 / 42:18 / 46:21 \\
Local + Jev (Broad, $\alpha=0.75$) & 85 & 81 (5.32\%) & 69 (4.53\%) & 76 (4.99\%) & 4 / 16 / 9 & 71:27 / 62:20 / 69:25 \\
Local + Jev (Matched) & 50 & 39 (2.56\%) & 33 (2.17\%) & 32 (2.10\%) & 11 / 17 / 18 & 25:23 / 21:15 / 21:21 \\
Local + Gemini (Matched) & 56 & 41 (2.69\%) & 36 (2.37\%) & 36 (2.37\%) & 15 / 20 / 20 & 27:23 / 23:14 / 24:20 \\
Local + Gemini and Jev (Matched) & 54 & 41 (2.69\%) & 35 (2.30\%) & 35 (2.30\%) & 13 / 19 / 19 & 27:23 / 23:15 / 24:21 \\
\bottomrule
\end{tabularx}
\par\medskip\parbox{\textwidth}{\footnotesize Inaccessible counts and paired transitions follow the BM25 / MiniLM / hybrid order. Pairing uses Adapted Original LRE for local methods and Length-Neutralized LRE for model-assisted methods.}
\par\endgroup
\smallskip
\begingroup
\centering
\footnotesize
\caption{Extended LoCoMo retrieval outcomes (1,527 questions).}
\label{tab:retrieve-locomo}
\setlength{\tabcolsep}{3pt}
\begin{tabularx}{\textwidth}{@{}Yrrrrll@{}}
\toprule
Method & Stored & BM25 & MiniLM & Hybrid & Inaccessible & Gain:loss \\
\midrule
Adapted Original LRE & 525 & 356 (23.31\%) & 293 (19.19\%) & 370 (24.23\%) & 169 / 232 / 155 & 0:0 / 0:0 / 0:0 \\
Length-Neutralized LRE & 601 & 356 (23.31\%) & 315 (20.63\%) & 379 (24.82\%) & 245 / 286 / 222 & 63:63 / 78:56 / 71:62 \\
\bottomrule
\end{tabularx}
\par\medskip\parbox{\textwidth}{\footnotesize Inaccessible counts and paired transitions follow the BM25 / MiniLM / hybrid order. Pairing uses Adapted Original LRE for local methods and Length-Neutralized LRE for model-assisted methods.}
\par\endgroup
\smallskip
\begingroup
\centering
\footnotesize
\caption{LoCoMo sensitivity grid. Cells give complete count / macro percentage.}
\label{tab:grid-locomo}
\begin{tabularx}{\textwidth}{@{}Yrrrr@{}}
\toprule
Method & 10\% & 20\% & 30\% & 40\% \\
\midrule
Adapted Original LRE & 250 / 16.34 & 525 / 34.05 & 762 / 49.62 & 966 / 63.19 \\
Length-Neutralized LRE & 314 / 20.45 & 601 / 39.14 & 799 / 52.25 & 998 / 65.47 \\
TF--IDF Centroid & 47 / 3.02 & 101 / 6.50 & 195 / 12.64 & 318 / 20.76 \\
Shortest-First & 52 / 3.32 & 145 / 9.29 & 236 / 15.15 & 349 / 22.95 \\
Relevance per Token & 304 / 19.89 & 511 / 33.13 & 731 / 47.68 & 915 / 59.45 \\
Boosted-Tree Relevance Scoring & 248 / 16.34 & 422 / 27.88 & 589 / 38.43 & 800 / 52.30 \\
Temporal LRE & -- & 516 / 33.68 & -- & -- \\
Full Memory & 1527 / 100.00 & 1527 / 100.00 & 1527 / 100.00 & 1527 / 100.00 \\
Length + Temporal LRE & -- & 585 / 38.30 & -- & -- \\
\bottomrule
\end{tabularx}
\par\medskip\parbox{\textwidth}{\footnotesize Each question-level count uses 1,527 questions. A dash indicates an unmeasured cell. Full Memory is unrestricted at each label.}
\par\endgroup
\end{table*}
\begin{table*}[tp]
\renewcommand{\arraystretch}{0.94}
\begingroup
\centering
\footnotesize
\setlength{\tabcolsep}{3pt}
\caption{SubtleMemory sensitivity grid. Cells give complete count / macro percentage. Local denotes Length-Neutralized LRE.}
\label{tab:grid-subtlememory}
\begin{tabularx}{\textwidth}{@{}Ylrrrr@{}}
\toprule
Method & Configuration & 10\% & 20\% & 30\% & 40\% \\
\midrule
Adapted Original LRE & \textemdash & 15 / 1.02 & 55 / 3.66 & 105 / 6.97 & 170 / 11.25 \\
Adapted Original LRE + Jev & Broad, $\alpha=0.25$ & 12 / 0.77 & 44 / 3.01 & 96 / 6.33 & 173 / 11.48 \\
Adapted Original LRE + Jev & Broad, $\alpha=0.50$ & 18 / 1.22 & 40 / 2.65 & 89 / 5.93 & 174 / 11.55 \\
Adapted Original LRE + Jev & Broad, $\alpha=0.75$ & 19 / 1.28 & 55 / 3.72 & 97 / 6.41 & 185 / 12.15 \\
Length-Neutralized LRE & \textemdash & 20 / 1.36 & 55 / 3.69 & 126 / 8.30 & 199 / 13.15 \\
Local + Jev & Broad, $\alpha=0.25$ & 17 / 1.12 & 63 / 4.24 & 122 / 8.05 & 198 / 13.02 \\
Local + Jev & Broad, $\alpha=0.50$ & 31 / 2.06 & 69 / 4.59 & 122 / 8.03 & 210 / 13.78 \\
Local + Jev & Broad, $\alpha=0.75$ & 47 / 3.10 & 85 / 5.61 & 139 / 9.17 & 230 / 15.17 \\
TF--IDF Centroid & \textemdash & 16 / 1.05 & 74 / 4.95 & 163 / 10.92 & 244 / 16.25 \\
Shortest-First & \textemdash & 123 / 8.04 & 353 / 23.04 & 550 / 36.01 & 695 / 45.50 \\
Relevance per Token & \textemdash & 28 / 1.79 & 84 / 5.54 & 159 / 10.51 & 256 / 16.75 \\
Observable-Feature Control & Broad, $\alpha=0.50$ & -- & 63 / 4.15 & -- & -- \\
Observable Length Control & Broad, $\alpha=0.50$ & -- & 103 / 6.73 & -- & -- \\
Random-Score Control & Broad, $\alpha=0.50$ & -- & 64 / 4.14 & -- & -- \\
Temporal LRE & \textemdash & -- & 72 / 4.79 & -- & -- \\
Full Memory & \textemdash & 1522 / 100.00 & 1522 / 100.00 & 1522 / 100.00 & 1522 / 100.00 \\
Length + Temporal LRE & \textemdash & -- & 87 / 5.83 & -- & -- \\
Observable-Feature Control & Matched, $\alpha=0.25$ & 19 / 1.28 & 59 / 3.90 & 123 / 8.13 & 196 / 12.96 \\
Observable-Feature Control & Matched, $\alpha=0.50$ & 18 / 1.23 & 57 / 3.74 & 118 / 7.78 & 195 / 12.89 \\
Observable-Feature Control & Matched, $\alpha=0.75$ & 17 / 1.15 & 57 / 3.73 & 117 / 7.72 & 201 / 13.25 \\
Random-Score Control & Matched, $\alpha=0.25$ & 23 / 1.55 & 67 / 4.42 & 121 / 7.97 & 202 / 13.27 \\
Random-Score Control & Matched, $\alpha=0.50$ & 20 / 1.34 & 64 / 4.22 & 126 / 8.32 & 217 / 14.24 \\
Random-Score Control & Matched, $\alpha=0.75$ & 22 / 1.46 & 63 / 4.17 & 126 / 8.32 & 215 / 14.07 \\
Local without Semantic Adjustment & \textemdash & 20 / 1.36 & 55 / 3.69 & 126 / 8.30 & 199 / 13.15 \\
Local + Gemini & Matched, $\alpha=0.25$ & 16 / 1.10 & 55 / 3.61 & 118 / 7.81 & 203 / 13.37 \\
Local + Gemini & Matched, $\alpha=0.50$ & 16 / 1.10 & 56 / 3.68 & 116 / 7.72 & 193 / 12.68 \\
Local + Gemini & Matched, $\alpha=0.75$ & 16 / 1.10 & 53 / 3.48 & 117 / 7.71 & 208 / 13.67 \\
Local + Gemini and Jev & Matched, $\alpha=0.25$ & 16 / 1.10 & 54 / 3.53 & 118 / 7.79 & 200 / 13.17 \\
Local + Gemini and Jev & Matched, $\alpha=0.50$ & 16 / 1.10 & 54 / 3.55 & 108 / 7.17 & 196 / 12.85 \\
Local + Gemini and Jev & Matched, $\alpha=0.75$ & 16 / 1.10 & 49 / 3.21 & 117 / 7.70 & 211 / 13.87 \\
Jev with Temporal Reweighting & Matched, $\alpha=0.50$ & -- & 50 / 3.28 & -- & -- \\
Local + Jev & Matched, $\alpha=0.25$ & 16 / 1.10 & 52 / 3.42 & 119 / 7.84 & 196 / 12.91 \\
Local + Jev & Matched, $\alpha=0.50$ & 16 / 1.10 & 50 / 3.28 & 107 / 7.06 & 191 / 12.55 \\
Local + Jev & Matched, $\alpha=0.75$ & 16 / 1.10 & 49 / 3.21 & 106 / 6.96 & 204 / 13.36 \\
\bottomrule
\end{tabularx}
\par\medskip\parbox{\textwidth}{\footnotesize Each question-level count uses 1,522 questions. Random-Score Control uses deterministic ranks. Broad and matched configurations use the 1,170-session and 427-session assessment populations, respectively. A dash in a result column indicates an unmeasured cell. Full Memory is unrestricted at each label.}
\par\endgroup
\end{table*}
\end{document}